\documentclass[pdflatex,sn-basic]{sn-jnl}

\usepackage{graphicx}
\usepackage{amsmath,amssymb}
\usepackage{booktabs}
\usepackage{siunitx}
\usepackage{xcolor}
\usepackage{lineno}

\begin{document}

\articletype{Research}

\title[Automated Spiral-Arm Pitch-Angle Estimation]{Automated Spiral-Arm Pitch-Angle Estimation in Galaxy Images Using Deep Learning}

\author[1]{\fnm{Ramil R.} \sur{Yavaev}}
\author*[1]{\fnm{Maxim V.} \sur{Polyakov}}\email{m.v.polyakov@volsu.ru}

\affil*[1]{\orgdiv{Department of Information Systems and Computer Modelling, Institute of Mathematics and Information Technology}, \orgname{Volgograd State University}, \orgaddress{\city{Volgograd}, \country{Russia}}}

\abstract{Automated estimation of spiral-arm pitch angles remains challenging because of projection effects, morphological variability, and limited observational measurements. We investigate a deep-learning framework combining synthetic galaxy modelling, geometry-aware preprocessing, MobileNetV2-based regression, and supervised adaptation to observational images. Without rotation augmentation, geometric preprocessing and spatial--frequency enhancement reduced the mean absolute error (MAE) from 1.613$^{\circ}$ to 0.987$^{\circ}$ on 2,200 synthetic test images. The quarter-turn model retained for observational transfer achieved an MAE of 1.012$^{\circ}$. A separate benchmark of 2,016 synthetic images revealed artificial distortions introduced by automatic deprojection of face-on galaxies. Outer-region moment estimation reduced the mean excess anisotropic stretching by 70.2\% relative to Otsu-based ellipse fitting. Direct synthetic-to-real transfer underperformed median-based prediction, whereas supervised adaptation to 79 observational galaxies yielded a cross-validated ensemble MAE of 5.364$^{\circ}$, a reduction of 15.5\% relative to the fold-specific median predictor under the adopted evaluation protocol. Catalogue-specific adaptation using 2,617 galaxies achieved an MAE of 5.462$^{\circ}$ on 393 held-out galaxies, reducing the error by 11.6\% relative to frozen cross-catalogue transfer, although the advantage over the training-set median remained statistically inconclusive. The benefits of full preprocessing observed in the synthetic domain were not reproduced on observational data, and substantial compression of the predicted pitch-angle distribution persisted after adaptation. These findings demonstrate that accurate recovery of synthetic spiral geometry does not guarantee reliable observational measurements, highlighting the importance of quality-controlled preprocessing, representative training data, and distribution-preserving regression.}


\maketitle

\section{Introduction}\label{sec:intro}

The winding of spiral arms is a distinctive morphological feature of disc galaxies. Since the introduction of the Hubble sequence, galactic morphology has provided an observational basis for investigating the organisation and evolution of galaxies \citep{Hubble1926,DobbsBaba2014}. Modern morphological catalogues distinguish a considerably wider range of structural features, including bars, rings, arm multiplicity, and flocculence \citep{NairAbraham2010,Willett2013}. Among these characteristics, spiral-arm winding contains information that is not fully captured by traditional Hubble type or bulge prominence \citep{Masters2019}.

The pitch angle quantifies the winding of spiral arms and is defined as the angle between the tangent to a spiral arm and the tangent to a circle centred on the galaxy nucleus. Small pitch angles correspond to tightly wound spirals, whereas large angles describe more open configurations. Observational studies have linked pitch angle to stellar mass, central velocity dispersion, rotation-curve shape, and central mass concentration \citep{SeigarJames1998,Seigar2006,Davis2015,YuHo2019}. Galactic rotation curves, in turn, provide information about the underlying dynamics of galaxies \citep{Pejch2023}. The reported relationship between pitch angle and supermassive black-hole mass has motivated the use of spiral morphology as an indirect probe of galactic nuclei \citep{Seigar2008,Berrier2013,DavisGrahamSeigar2017}. The strength of these relationships, however, depends on sample selection and measurement methodology \citep{DiazGarcia2019,YuHo2019}.

The astrophysical significance of pitch angle extends beyond empirical scaling relations. The geometry of spiral patterns reflects the dynamics of the galactic disc, including differential rotation, gravitational instabilities, and the evolution of collective density perturbations \citep{LinShu1964,DOnghia2013,Grand2013,DobbsBaba2014,Pejch2023}. Numerical studies also demonstrate the coexistence of central bars and persistent multi-armed spiral patterns \citep{Khrapov2021}. Real spiral arms, however, need not follow logarithmic trajectories with constant pitch: substantial radial and arm-to-arm variations have been documented in observational galaxies \citep{LinShu1964,DOnghia2013,Grand2013,DobbsBaba2014}. A global pitch angle should therefore be understood as an effective geometric descriptor rather than a complete representation of spiral structure.

The growing volume of astronomical imaging data has motivated the development of automated methods for galaxy morphology measurements \citep{York2000,Abazajian2009,Ivezic2019}. Citizen-science projects and their subsequent extensions based on deep learning have enabled morphological characterisation of large galaxy populations \citep{Lintott2008,Willett2013,Walmsley2022}. Nevertheless, categorical descriptions of spiral-arm winding do not provide the continuous angular measurements required for quantitative investigations of spiral morphology.

Several established methods address this problem by explicitly encoding the geometry of spiral structure. Fourier-based approaches identify dominant logarithmic spiral modes \citep{Davis2012,SavchenkoReshetnikov2013}, SpArcFiRe extracts individual arm segments and fits logarithmic spiral arcs \citep{DavisHayes2014}, and Spirality compares galaxy images with spiral templates of known pitch \citep{Shields2022}. Probabilistic reconstruction of spiral structure from citizen-science traces provides another route to quantitative morphological measurements \citep{Lingard2021}. Although these techniques have enabled large-sample investigations of spiral structure \citep{Hart2017}, the inferred angles remain sensitive to geometric deprojection, radial coverage, arm segmentation, and morphological irregularity \citep{HewittTreuthardt2020}.

Convolutional neural networks (CNNs) offer a different approach in which morphological representations are learned directly from image pixels. Their effectiveness has been demonstrated in galaxy classification, detailed morphological characterisation, and spiral-arm multiplicity estimation \citep{Dieleman2015,HuertasCompany2015,DominguezSanchez2018,Barchi2020,Walmsley2022,Lee2025}. Pitch-angle regression poses a different problem: the network must recover spiral geometry from images affected by projection and photometric variations. Moreover, relatively few galaxies have reliable reference pitch-angle measurements.

Synthetic astronomical images offer a means of overcoming the scarcity of labelled data \citep{SmithGeach2019}. Here, we generate galaxies with prescribed geometric parameters, including the spiral-arm pitch angle. However, a network trained on synthetic images may learn features that are absent from real observations, a familiar problem in transfer learning and domain adaptation \citep{PanYang2010,ShortenKhoshgoftaar2019,Ciprijanovic2023}. Automatic disc deprojection introduces a further complication: the preprocessing procedure can alter the very geometry that the network is intended to recover.

In this work, we examine how synthetic galaxy modelling, geometric preprocessing, and supervised adaptation affect the accuracy of spiral-arm pitch-angle regression. Using galaxies with prescribed geometries, we investigate the contributions of geometric preprocessing and spatial--frequency enhancement and quantify the distortions introduced by automatic deprojection. We then examine the transfer of synthetic-domain models to observational images using the catalogues of \citet{YuHo2019} and \citet{Hart2017}.

Our principal finding is that the benefits of geometric preprocessing in synthetic images do not necessarily carry over to observations. Automatic deprojection can distort even face-on galaxies, although much of this distortion can be reduced by estimating disc geometry from the outer galactic regions. Supervised adaptation improves prediction accuracy relative to direct transfer, but the resulting predictions remain concentrated within a substantially narrower angular range than the reference measurements.

The remainder of this paper is organised as follows. Section~\ref{sec:methods} describes the computational methods and experimental design. Section~\ref{sec:results} presents the numerical results. Their interpretation and astrophysical implications are discussed in Sect.~\ref{sec:discussion}, followed by the conclusions in Sect.~\ref{sec:conclusions}.

\section{Materials and methods}\label{sec:methods}

\subsection{Study design and data sources}\label{sec:data}

\begin{figure}[htbp]
	\centering
	\includegraphics[width=0.96\textwidth]{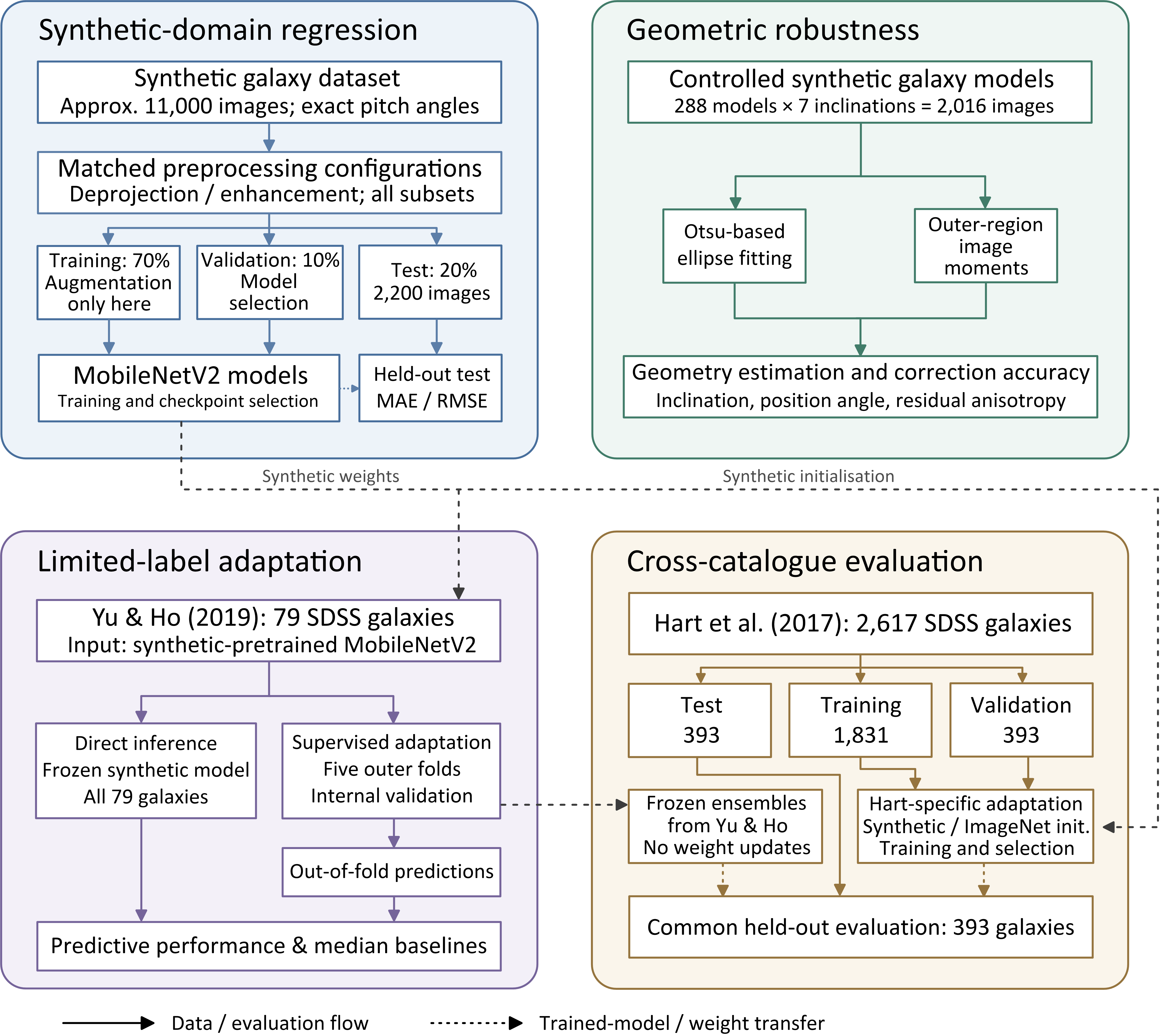}
	\caption{Overview of the experimental framework for spiral-arm pitch-angle estimation. Solid arrows indicate data and evaluation flows, whereas dashed arrows denote the transfer of trained models or weights.}
	\label{fig:pipeline}
\end{figure}

We use four datasets to investigate pitch-angle regression in synthetic and observational galaxies (Fig.~\ref{fig:pipeline}). Two synthetic datasets are used to assess regression accuracy and the reliability of automatic deprojection, while two observational datasets are used to study supervised adaptation and cross-catalogue transfer.

The synthetic regression dataset comprised approximately 11,000 galaxy images with prescribed pitch angles between $5^{\circ}$ and $35^{\circ}$. The images were divided into training, validation, and test subsets in a 70:10:20 proportion, yielding 2,200 held-out test images. A separate geometry benchmark comprised 288 intrinsic galaxy models rendered at seven viewing inclinations, resulting in 2,016 images with known projection parameters. The latter dataset was used exclusively to assess automatic geometry estimation and correction, independently of neural-network training.

The first observational dataset comprised the complete sample of 79 spiral galaxies with reference pitch-angle measurements reported by \citet{YuHo2019}. The corresponding SDSS images were obtained at a resolution of $600\times600$ pixels. This dataset was used to evaluate direct synthetic-to-real inference and supervised adaptation through five-fold cross-validation.

The second observational dataset was constructed from the SpArcFiRe pitch-angle measurements reported by \citet{Hart2017}, retrieved through version 1.0.1 of the Galaxy PAnDa database \citep{WadsackStewart2026}. The reference pitch angle for each galaxy represents a length-weighted average of the selected spiral-arm segments. Of the 3,028 unique catalogue entries, 410 could not be matched to Galaxy Zoo 2 within a matching radius of 5 arcsec, and one yielded an ambiguous match. The remaining 2,617 galaxies were matched to SDSS images from the Galaxy Zoo 2 archive \citep{Willett2013,Willett2013Dataset}. The sample was partitioned into training (1,831), validation (393), and test (393) subsets using stratification based on pitch-angle deciles. The common test subset was used to assess both frozen cross-catalogue transfer and catalogue-specific adaptation. Galaxy Zoo 2 classifications additionally enabled morphology-resolved evaluation of barred and unbarred systems \citep{Willett2013,Hart2016}.

Both observational catalogues were examined during methodological development. The Yu and Ho experiments therefore assess cross-validated performance within a single catalogue, while the Hart experiments assess cross-catalogue transfer and performance on a held-out test subset. Neither constitutes a fully blind external validation.

\subsection{Parametric generation of spiral galaxies}\label{sec:generator}

Synthetic galaxy images were generated using a parametric surface-brightness model combining an extended stellar disc, a central bulge, logarithmic spiral arms, and an optional stellar bar. The geometry of each idealised spiral arm is described by
\begin{equation}
	r(\theta)=r_0\exp[\theta\tan(\psi)],
	\label{eq:spiral}
\end{equation}
where $r$ is the radial distance, $\theta$ is the azimuthal angle, $r_0$ is a reference radius, and $\psi$ is the intrinsic pitch angle.

The stellar disc and central bulge are represented by exponential and S\'ersic-like surface-brightness profiles, respectively,
\begin{align}
	I_{\mathrm{d}}(r_{\mathrm{d}})
	&\propto \exp\left(-\frac{r_{\mathrm{d}}}{h_{\mathrm{d}}}\right),
	\label{eq:disc_profile}\\
	I_{\mathrm{b}}(r)
	&\propto \exp\left\{-b_n
	\left[\left(\frac{r}{R_{\mathrm{e}}}\right)^{1/n}-1\right]\right\},
	\label{eq:bulge_profile}
\end{align}
where $h_{\mathrm{d}}$ is the disc scale length, $r_{\mathrm{d}}$ is the elliptical radial coordinate accounting for intrinsic disc ellipticity, $R_{\mathrm{e}}$ is the effective bulge radius, $n$ is the S\'ersic index, and $b_n\approx 2n-1/3$. The disc profile is smoothly truncated at large radii.

Spiral arms are represented by finite-width luminosity ridges centred on the logarithmic trajectories defined by Eq.~\eqref{eq:spiral}. Their intensity decreases with the azimuthal separation $r|\Delta\theta|$ from the nearest ridge at a fixed radius, where $\Delta\theta$ denotes the angular deviation from the ridge. The arm-width parameter $w$ therefore specifies a characteristic width in the azimuthal direction rather than perpendicular to the spiral trajectory. The arm intensity is additionally modulated by the underlying disc profile and spatially correlated fluctuations, allowing variations in arm contrast and flocculence.

The optional stellar bar follows a Ferrers-type profile,
\begin{equation}
	I_{\mathrm{bar}}(m)\propto
	\begin{cases}
		(1-m^2)^2, & m<1,\\
		0, & m\geq1,
	\end{cases}
	\label{eq:bar_profile}
\end{equation}
where $m^2=x_{\mathrm{b}}^2/a_{\mathrm{b}}^2+y_{\mathrm{b}}^2/b_{\mathrm{b}}^2$, $(x_{\mathrm{b}},y_{\mathrm{b}})$ are coordinates aligned with the bar principal axes, and $a_{\mathrm{b}}$ and $b_{\mathrm{b}}$ are its semi-major and semi-minor axes. Bar orientation, elongation, and relative brightness are varied independently of the prescribed pitch angle.

The luminosity components are combined into three colour channels, with redder emission from the disc, bulge, and bar, and bluer emission from the spiral arms. Dust attenuation is represented by displaced dust lanes and stochastic extinction patterns. The resulting surface-brightness distribution is projected onto the image plane under the thin-disc approximation using prescribed inclination and position angles. Gaussian point-spread-function (PSF) blurring, sky background gradients, Poisson and Gaussian read noise, and foreground stellar sources are subsequently introduced in the detector plane. A nonlinear intensity transformation approximates the appearance of astronomical RGB images.

For the synthetic regression dataset, pitch angles, viewing inclinations, and position angles were sampled uniformly from $[5^{\circ},35^{\circ}]$, $[0^{\circ},85^{\circ}]$, and $[0^{\circ},180^{\circ}]$, respectively. Arm multiplicities were sampled uniformly from one to six. In the normalised image-plane coordinates, the disc scale length varied between 0.28 and 0.46, the effective bulge radius between 0.06 and 0.18, and the azimuthal spiral-arm width parameter $w$ between 0.018 and 0.045. The intrinsic disc axis ratio ranged from 0.96 to 1.0, the S\'ersic index from 1.2 to 3.5, the bulge fraction from 0.06 to 0.32, and the arm contrast from 0.35 to 1.10. Bars were introduced with a probability of 0.55, with semi-major axes between 0.18 and 0.50 and axis ratios between 0.22 and 0.55. The flocculence and dust attenuation parameters were sampled uniformly from $[0,0.75]$. Both face-on and projected images were rendered at a resolution of $600\times600$ pixels. The projected images served as regression inputs, with target labels assigned directly from the intrinsic spiral geometry.

\begin{figure}[htbp]
	\centering
	\includegraphics[width=0.9\textwidth]{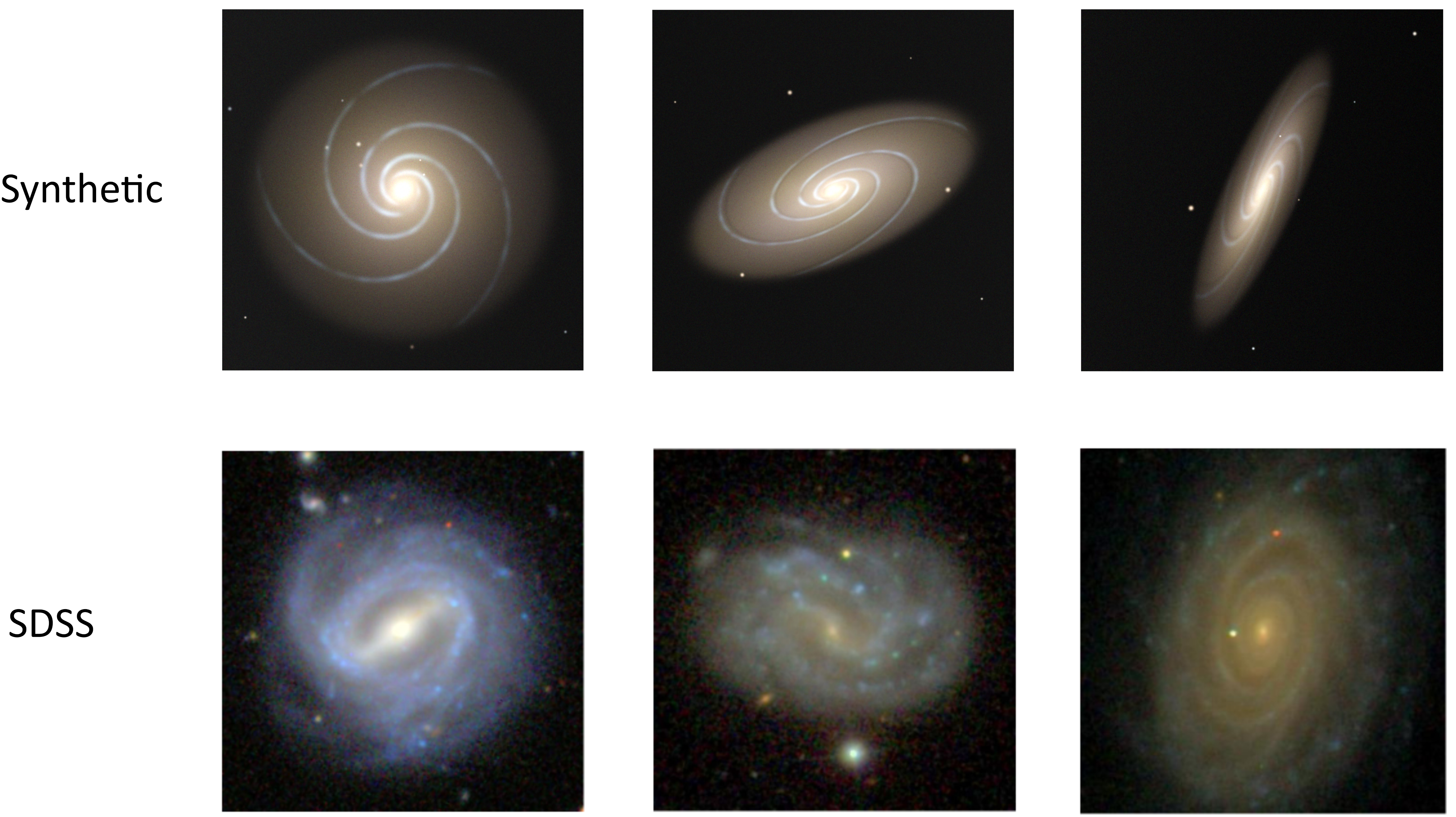}
	\caption{Representative synthetic spiral galaxies generated using the parametric surface-brightness model (top row) and observational SDSS galaxies (bottom row).}
	\label{fig:examples}
\end{figure}

The generator is intended to reproduce the morphological and photometric diversity of spiral galaxies rather than their full emission physics. Representative synthetic and observational images are compared in Fig.~\ref{fig:examples}.

\subsection{Image preprocessing}\label{sec:preprocessing}

Image preprocessing accounts for variations in apparent galaxy size, projection-induced distortion, and the visibility of spiral structure. We examine geometric preprocessing and spatial--frequency enhancement separately and in combination.

\subsubsection{Automatic disc geometry estimation and deprojection}\label{sec:deprojection}

Under the thin-disc approximation, an intrinsically circular disc inclined relative to the line of sight appears elliptical. Its inclination and the corresponding correction factor are estimated as
\begin{equation}
	\hat{i}=\arccos(q), \qquad
	s_y=\frac{1}{q}, \qquad
	q=\frac{b}{a},
	\label{eq:inclination}
\end{equation}
where $a$ and $b$ are the estimated major and minor diameters, respectively.

Two procedures for estimating disc geometry were considered. The first applies Otsu thresholding, morphological closing with a $5\times5$ kernel, and ellipse fitting to the largest external contour. The second estimates disc geometry from weighted second-order moments of the outer galactic region, thereby reducing the influence of central bulges and bars.

In the outer-region moment method, greyscale intensities are first scaled to $[0,1]$ and smoothed with a Gaussian kernel ($\sigma=1.2$ pixels). The background level $B$ is estimated as the median intensity within the outermost 10\% border region, while the background noise scale is estimated as $\sigma_B=\max\{1.4826\,\mathrm{MAD},1/255\}$. The background-subtracted signal is defined as
\begin{equation}
	S(x,y)=\max\{I_{\mathrm{g}}(x,y)-B,0\},
	\label{eq:background_signal}
\end{equation}
where $I_{\mathrm{g}}$ denotes the smoothed greyscale intensity. Galaxy pixels are identified using a threshold of twice the estimated background noise, with an adaptive threshold employed when fewer than 800 pixels are detected.

An initial galaxy centre is estimated using square-root signal weights. The outer region $\Omega_{\mathrm{out}}$ is defined by the radial boundaries
\begin{equation}
	\begin{aligned}
		r_{\mathrm{in}}&=
		\max\{0.12\min(H,W),Q_{0.35}(r)\},\\
		r_{\mathrm{out}}&=Q_{0.97}(r),
	\end{aligned}
\end{equation}
where $H$ and $W$ are the image dimensions and $Q_p(r)$ denotes the weighted radial quantile. For pixels within this region, the weights are defined as $w_j=\min\{\sqrt{S_j},w_{0.90}\}$, where $w_{0.90}$ is the 90th percentile of the square-root signal values. The weighted centre and covariance matrix are then calculated as
\begin{equation}
	\begin{aligned}
		\bar{\mathbf{x}}&=
		\frac{\sum_j w_j\mathbf{x}_j}
		{\sum_j w_j},\\
		\mathbf{M}&=
		\frac{\sum_j w_j
			(\mathbf{x}_j-\bar{\mathbf{x}})
			(\mathbf{x}_j-\bar{\mathbf{x}})^{\mathrm{T}}}
		{\sum_j w_j},
	\end{aligned}
	\label{eq:outer_moments}
\end{equation}
where the summation extends over $\Omega_{\mathrm{out}}$. The apparent axis ratio is obtained from the eigenvalues of $\mathbf{M}$,
\begin{equation}
	q=\sqrt{\frac{\lambda_{\min}}{\lambda_{\max}}},
	\label{eq:moment_axis_ratio}
\end{equation}
while the eigenvector associated with $\lambda_{\max}$ determines the major-axis orientation. The major diameter is estimated as twice the weighted 98.5th percentile of the absolute centred coordinates projected onto the major axis, subject to a minimum diameter of 20 pixels.

For either geometry estimator, the anisotropic correction is defined by
\begin{equation}
	\mathbf{A}=\mathbf{I}_2+
	\left(\frac{1}{q}-1\right)
	\mathbf{u}_{\perp}\mathbf{u}_{\perp}^{\mathrm{T}},
	\label{eq:deprojection_matrix}
\end{equation}
where $\mathbf{I}_2$ is the identity matrix and $\mathbf{u}_{\perp}=(-\sin\hat{\phi},\cos\hat{\phi})^{\mathrm{T}}$ is the unit vector along the estimated minor axis. This transformation preserves distances along the major axis while compensating for minor-axis foreshortening.

Geometric correction, centring, and isotropic resizing are combined into a single affine transformation, producing a $224\times224$ image with a field of view corresponding to 1.55 estimated major diameters. Anisotropic correction is omitted when geometry estimation fails or $q<0.12$, in which case the image is resized without deprojection. The outer-region moment estimator additionally requires at least 800 pixels within $\Omega_{\mathrm{out}}$.

Outer-region moment estimation was employed in the synthetic source model and in the geometry-aware Hart regression configurations. Otsu-based ellipse fitting was retained as a reference method in the controlled geometry benchmark.

\subsubsection{Spatial--frequency enhancement}\label{sec:enhancement}

Spatial--frequency enhancement is applied to the luminance channel of the CIELAB colour representation while retaining the original chromatic channels.

The luminance image $L$ is first sharpened by unsharp masking,
\begin{equation}
	L_{\mathrm{s}}=1.5L-0.5(G_{\sigma}*L),
	\qquad \sigma=1,
	\label{eq:unsharp}
\end{equation}
where $G_{\sigma}$ is a Gaussian kernel with standard deviation $\sigma$ in pixels. After intensity clipping, contrast-limited adaptive histogram equalisation (CLAHE) with a clip limit of 1.5 and an $8\times8$ tile grid yields the locally enhanced image $L_{\mathrm{c}}$.

Intermediate spatial scales are emphasised by Fourier-domain filtering,
\begin{equation}
	L_{\mathrm{f}}=\mathcal{N}\left(\left|\mathcal{F}^{-1}[H_{\mathrm{bp}}\mathcal{F}(L_{\mathrm{c}})]\right|\right),
	\label{eq:frequency_filter}
\end{equation}
where $\mathcal{F}$ denotes the discrete Fourier transform, $\mathcal{N}$ is min--max normalisation to the intensity interval $[0,255]$, and $H_{\mathrm{bp}}$ is a radial band-pass filter with cutoffs of 5 and 60 Fourier-grid units and Gaussian smoothing of width $\sigma=3$ for $224\times224$ images. The final luminance image is obtained as
\begin{equation}
	L_{\mathrm{out}}=
	0.7L_{\mathrm{c}}+0.3L_{\mathrm{f}}.
	\label{eq:enhanced_image}
\end{equation}

\begin{figure}[htbp]
	\centering
	\includegraphics[width=0.85\textwidth]{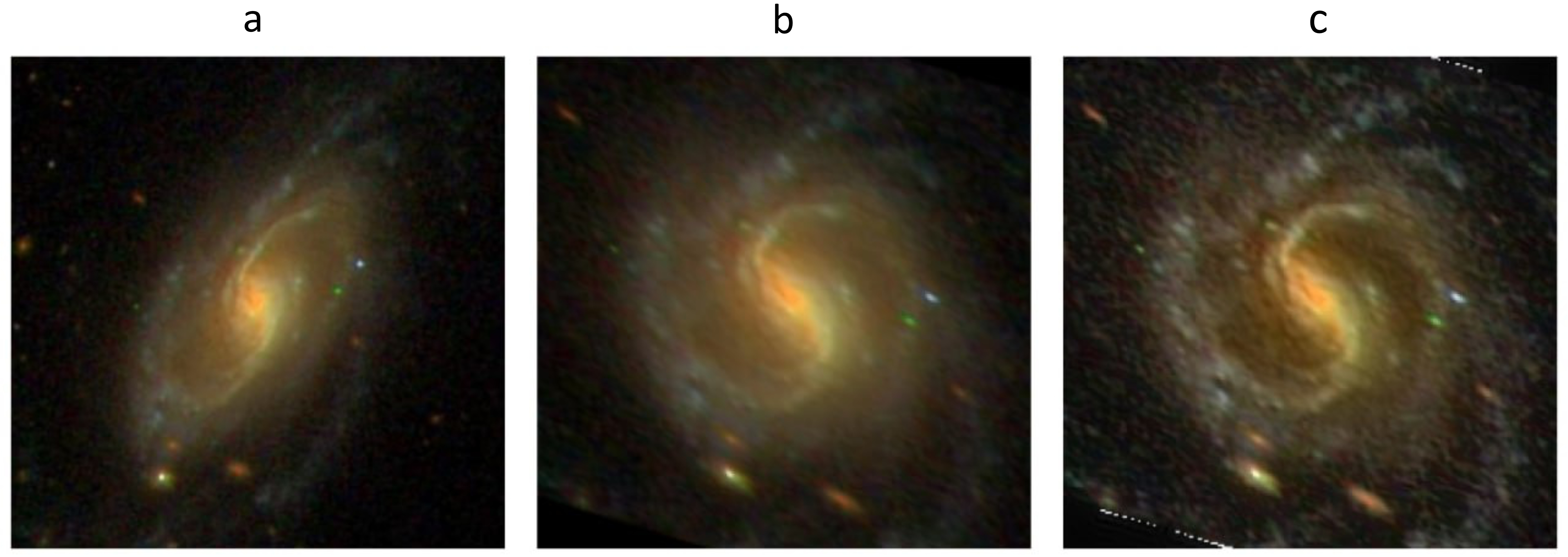}
	\caption{Sequential image preprocessing: (a) original galaxy image, (b) geometrically deprojected image, and (c) deprojected image after spatial--frequency enhancement.}
	\label{fig:preprocessing}
\end{figure}

The enhanced luminance and original chromatic channels are subsequently converted back to RGB. Figure~\ref{fig:preprocessing} illustrates the sequential application of geometric correction and spatial--frequency enhancement.

\subsubsection{Preprocessing configurations}\label{sec:preprocessing_configs}

Four preprocessing configurations were considered in the synthetic regression experiments: Raw (direct image resizing), Enhancement (spatial--frequency enhancement without deprojection), Deprojection (geometry estimation, centring, geometric correction, and resizing without enhancement), and Full (Deprojection followed by enhancement).

For the Hart experiments, apparent galaxy size was treated as an additional source of variability. Isotropic scale normalisation was performed by identifying the central galactic component, extracting a centred square region, and resizing it without changing the apparent axis ratio. Four configurations were evaluated: Raw (direct resizing), Scale (isotropic scale normalisation), Deprojection (scale normalisation followed by geometric preprocessing), and Full (Deprojection followed by spatial--frequency enhancement). Both Scale and Deprojection used the scale-normalised $600\times600$ image as an intermediate input. However, Deprojection additionally estimated disc geometry and applied the affine transformation described in Sect.~\ref{sec:deprojection}, including centring, resizing, and, where applicable, anisotropic correction. In both the synthetic and Hart experiments, the Deprojection configuration combines several geometric operations. The comparisons therefore assess the complete preprocessing procedure rather than anisotropic stretching alone.

\subsection{Regression model and supervised adaptation}\label{sec:model}

\subsubsection{Network architecture and learning objectives}

MobileNetV2 \citep{Sandler2018} was employed as the convolutional backbone, with initial weights obtained from ImageNet pretraining \citep{Deng2009}. Its classification head was replaced by global average pooling and three fully connected layers containing 512, 256, and 128 units, respectively. Each layer was followed by a rectified linear activation, batch normalisation, and dropout with probabilities of 0.4, 0.2, and 0.1.

Before entering the convolutional backbone, RGB intensities were scaled to $[0,1]$ and standardised channel-wise using the ImageNet means $(0.485,0.456,0.406)$ and standard deviations $(0.229,0.224,0.225)$. The pretrained batch-normalisation statistics of the backbone were kept fixed during fine-tuning.

\begin{figure}[htbp]
	\centering
	\includegraphics[width=0.75\textwidth]{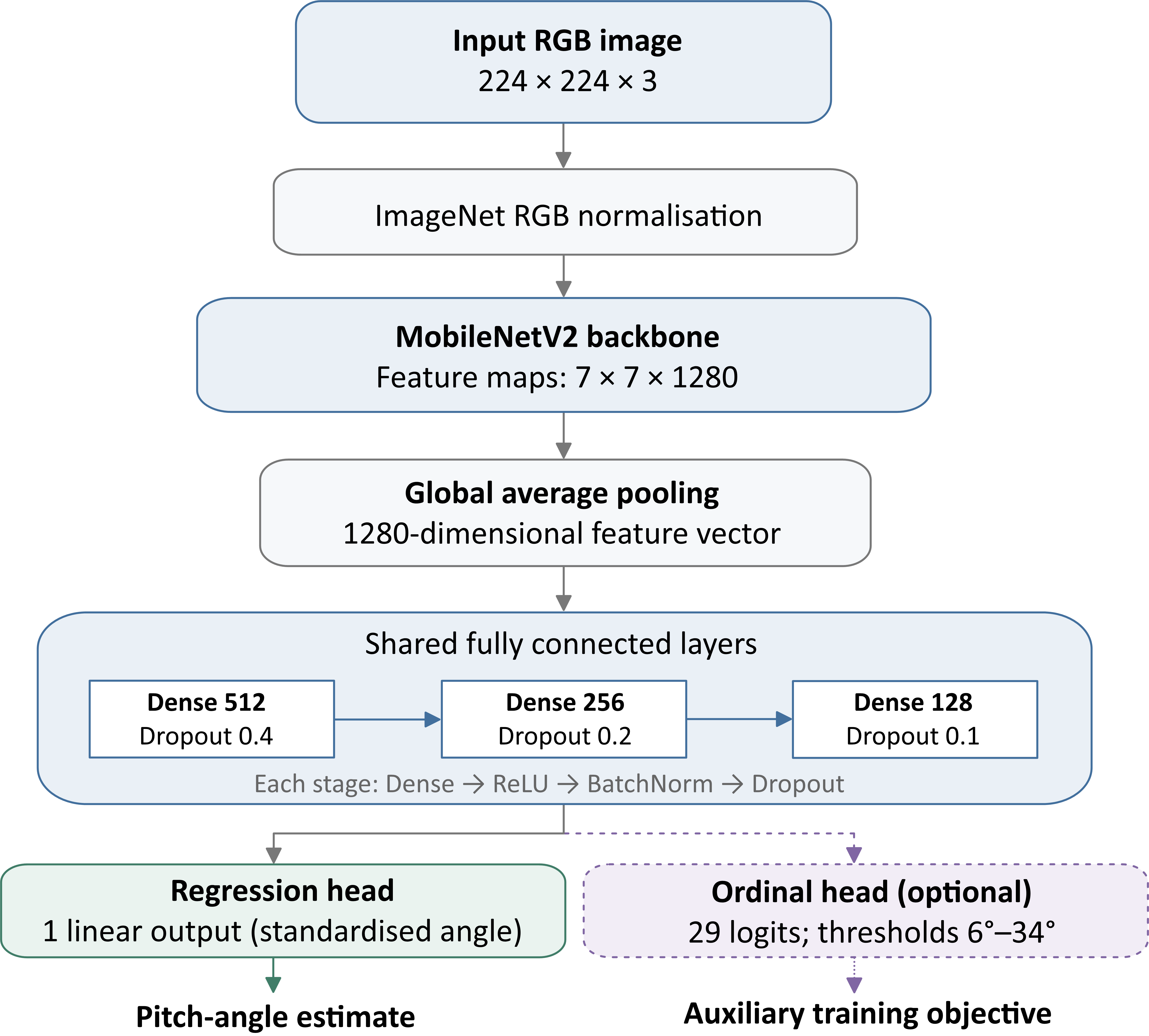}
	\caption{MobileNetV2-based regression architecture with an optional ordinal head for auxiliary supervision during observational adaptation.}
	\label{fig:architecture}
\end{figure}

The network architecture comprises a continuous regression head and an optional auxiliary ordinal head operating on the shared 128-dimensional feature representation (Fig.~\ref{fig:architecture}). Target pitch angles are standardised using statistics obtained exclusively from the corresponding training subset,
\begin{equation}
	z_k=\frac{\psi_k-\mu_{\mathrm{tr}}}{\sigma_{\mathrm{tr}}},
	\qquad
	\hat{\psi}_k=\sigma_{\mathrm{tr}}\hat{z}_k+\mu_{\mathrm{tr}},
	\label{eq:target_standardisation}
\end{equation}
where $\mu_{\mathrm{tr}}$ and $\sigma_{\mathrm{tr}}$ denote the training-set mean and standard deviation, and $\hat{z}_k$ is the regression output. The regression objective is defined using the SmoothL1 loss,
\begin{equation}
	\mathcal{L}_{\mathrm{reg}}=
	\frac{1}{N}\sum_{k=1}^{N}
	\ell_{\beta}(\hat{z}_k-z_k),
	\label{eq:regression_loss}
\end{equation}

\begin{equation}
	\ell_{\beta}(e)=
	\begin{cases}
		e^2/(2\beta), & |e|<\beta,\\
		|e|-\beta/2, & |e|\geq\beta,
	\end{cases}
\end{equation}
with $\beta=0.5$ in standardised target units. Here, $N$ denotes the number of samples over which the loss is evaluated.

For observational adaptation, auxiliary ordinal supervision was introduced using $J=29$ ordered thresholds, $t_j=(5+j)^{\circ}$, $j=1,\ldots,J$. The corresponding binary targets are $y_{kj}^{\mathrm{ord}}=\mathbb{I}(\psi_k>t_j)$, while $p_{kj}$ denotes the predicted exceedance probability. The ordinal loss and monotonicity penalty are defined as

\begin{align}
	\mathcal{L}_{\mathrm{ord}}
	&=-\frac{1}{NJ}\sum_{k=1}^{N}\sum_{j=1}^{J}
	\left[
	y_{kj}^{\mathrm{ord}}\log p_{kj}
	\right.
	\nonumber\\
	&\qquad\left.
	+(1-y_{kj}^{\mathrm{ord}})\log(1-p_{kj})
	\right],
	\label{eq:ordinal_loss}\\
	\mathcal{L}_{\mathrm{mono}}
	&=\frac{1}{N(J-1)}
	\sum_{k=1}^{N}\sum_{j=1}^{J-1}
	\max(0,p_{k,j+1}-p_{kj}).
	\label{eq:monotonicity_loss}
\end{align}

The resulting multitask objective is
\begin{equation}
	\mathcal{L}=
	\mathcal{L}_{\mathrm{reg}}
	+\lambda_{\mathrm{ord}}\mathcal{L}_{\mathrm{ord}}
	+\lambda_{\mathrm{mono}}\mathcal{L}_{\mathrm{mono}},
	\label{eq:multitask}
\end{equation}
with default coefficients $\lambda_{\mathrm{ord}}=0.25$ and $\lambda_{\mathrm{mono}}=0.05$. The auxiliary head provides additional supervision of the shared representation, whereas the final pitch-angle estimate is obtained exclusively from the continuous regression output.

\subsubsection{Training protocols}

We trained the models by progressively unfreezing the convolutional backbone and selected checkpoints with the lowest validation MAE. The training schedules are given in Table~\ref{tab:training_protocols}.

\begin{table}[htbp]
	\caption{Training schedules for the synthetic source model and observational adaptation experiments. Learning rates are initial values for the corresponding training stages. The final Yu and Ho stage was conditional on validation performance.}
	\label{tab:training_protocols}
	\centering
	\small
	\begin{tabular}{lccc}
		\toprule
		Parameter & Synthetic & Yu and Ho & Hart \\
		\midrule
		Batch size & 32 & 8 & 16 \\
		\addlinespace
		\multicolumn{4}{l}{\textit{Stage 1: frozen backbone}} \\
		Maximum epochs & 40 & 70 & 10 \\
		Head learning rate
		& $10^{-3}$ & $7\times10^{-4}$ & $7\times10^{-4}$ \\
		\addlinespace
		\multicolumn{4}{l}{\textit{Stage 2: partial fine-tuning}} \\
		Unfrozen blocks & 3 & 1 & 5 \\
		Maximum epochs & 60 & 70 & 25 \\
		Backbone learning rate
		& $3\times10^{-5}$ & $10^{-5}$ & $3\times10^{-5}$ \\
		Head learning rate
		& $1.5\times10^{-4}$ & $5\times10^{-5}$ & $10^{-4}$ \\
		\addlinespace
		\multicolumn{4}{l}{\textit{Stage 3: extended fine-tuning}} \\
		Unfrozen blocks & -- & 2 & 12 \\
		Maximum epochs & -- & 45 & 20 \\
		Backbone learning rate
		& -- & $5\times10^{-6}$ & $10^{-5}$ \\
		Head learning rate
		& -- & $2.5\times10^{-5}$ & $5\times10^{-5}$ \\
		\bottomrule
	\end{tabular}
\end{table}

The synthetic source model was optimised using AdamW with a weight decay coefficient of $10^{-4}$. Training augmentation included horizontal and vertical reflections, brightness and contrast perturbations of up to 20\%, and in-plane rotations. Three rotation policies were compared: no rotation, arbitrary-angle rotations within $[-180^{\circ},180^{\circ}]$, and exact quarter-turn rotations. The synthetic model trained with full preprocessing and quarter-turn augmentation was retained for subsequent observational transfer.

\subsubsection{Adaptation under limited labelled-data availability}

The Yu and Ho sample was used to compare frozen synthetic-to-real inference with supervised observational adaptation. Four combinations of initialisation (ImageNet or synthetic pretraining) and prediction architecture (regression or multitask) were evaluated using training budgets of 10, 20, and 40 galaxies, together with the maximum available training subset. When transferring the synthetic model, the regression output was adjusted to account for differences in target standardisation, and the optional ordinal head was initialised separately. At the maximum training budget, the numbers of galaxies in the training, internal validation, and outer test subsets were 50/13/16, 50/13/16, 52/12/15, 51/12/16, and 51/12/16 across the five outer folds, respectively. Each of the 79 galaxies was included in an outer test subset exactly once.

Adaptation employed AdamW with a weight decay coefficient of $5\times10^{-4}$ and the training schedule given in Table~\ref{tab:training_protocols}. The final fine-tuning stage was performed only if the preceding stage reduced the internal validation MAE by at least $0.05^{\circ}$.

At the maximum training budget, five synthetic-pretrained multitask configurations were additionally evaluated: unweighted training, two loss-reweighting strategies, balanced sampling, and increased ordinal supervision ($\lambda_{\mathrm{ord}}=0.5$). Reweighting and sampling were based on four pitch-angle intervals with boundaries at $10^{\circ}$, $20^{\circ}$, and $30^{\circ}$. For an interval containing $n_b$ training samples, the unnormalised weight was defined as
\begin{equation}
	w_b\propto\max(n_b,1)^{-\alpha},
	\label{eq:balanced_weights}
\end{equation}
with $\alpha=0.5$ or $1$ for loss reweighting and $\alpha=0.5$ for balanced sampling. The weight ratio among occupied intervals was limited to three, and the weights were normalised to unit mean over the training samples.

Each configuration was trained using two random seeds, with ensemble predictions obtained by arithmetic averaging,
\begin{equation}
	\hat{\psi}_{\mathrm{ens}}=
	\frac{1}{M}\sum_{m=1}^{M}\hat{\psi}_m,
	\qquad M=2.
	\label{eq:ensemble}
\end{equation}

An optional affine calibration was estimated from the internal validation subset by minimising
\begin{equation}
	\min_{\substack{0\leq a\leq2\\b\in\mathbb{R}}}
	\left[
	\frac{1}{N_{\mathrm{val}}}
	\sum_{k=1}^{N_{\mathrm{val}}}
	(a\hat{\psi}_k+b-\psi_k)^2
	+4(a-1)^2
	\right].
	\label{eq:affine_calibration}
\end{equation}
Calibrated predictions were restricted to $[0^{\circ},90^{\circ}]$. All experiments employed five outer cross-validation folds with a fixed internal validation subset within each fold. Ensemble configuration and calibration policy were selected according to internal validation MAE, using leave-one-out calibration scores for the calibrated alternatives. The corresponding outer test labels were not used for within-fold ensemble configuration or calibration selection.

\subsubsection{Cross-catalogue transfer and large-sample adaptation}

The Hart experiments compared frozen transfer of the Yu and Ho models with catalogue-specific supervised adaptation. Four combinations of initialisation and prediction architecture were evaluated under full preprocessing. Three additional synthetic-pretrained multitask models employed the Raw, Scale, and Deprojection configurations defined in Sect.~\ref{sec:preprocessing_configs}, yielding seven configurations in total.

For frozen cross-catalogue inference, we averaged predictions from the five fold-specific reference models trained on the Yu and Ho sample. The selected ensemble similarly combined the five fold-specific ensembles, each containing two independently trained models. All network weights were kept fixed.

Catalogue-specific training followed the three-stage schedule in Table~\ref{tab:training_protocols}. Among the four synthetic-pretrained multitask preprocessing configurations, the model with the lowest validation MAE was selected and trained using an additional random seed. The final ensemble predictions were obtained according to Eq.~\eqref{eq:ensemble}. For the catalogue-specific training stage, preprocessing configuration and checkpoint selection were completed using the Hart validation subset before evaluation of the resulting models on the held-out test subset.

\subsection{Evaluation design and statistical analysis}\label{sec:metrics}

\subsubsection{Synthetic-domain evaluation}

The preprocessing configurations defined in Sect.~\ref{sec:preprocessing_configs} were evaluated using independently trained models with common data partitions, ImageNet initialisation, and matched optimisation and checkpoint-selection conditions. Rotation augmentation was disabled to ensure a consistent comparison of the preprocessing configurations. The three rotation policies described in Sect.~\ref{sec:model} were subsequently compared using full preprocessing. All models were evaluated on the same held-out synthetic test set of 2,200 images.

Inclination-dependent prediction errors were evaluated for the Full configuration with arbitrary-angle rotation augmentation within six angular intervals of width $15^{\circ}$ spanning $0^{\circ}$--$90^{\circ}$, with the actual inclination range limited to $85^{\circ}$ by the generator. The association between absolute prediction error and generator-defined flocculence was assessed for the quarter-turn source model using Spearman's rank correlation coefficient.

\subsubsection{Controlled geometry benchmark}\label{sec:geometry_design}

Automatic disc geometry estimation was evaluated independently of neural-network prediction using a balanced factorial design comprising six arm multiplicities, six pitch-angle intervals of width $5^{\circ}$, two bar configurations, and four independent realisations per combination. The resulting 288 intrinsic galaxy models were rendered at seven inclinations,
\begin{equation}
	i\in\{0^{\circ},15^{\circ},30^{\circ},
	45^{\circ},60^{\circ},75^{\circ},85^{\circ}\},
\end{equation}
yielding 2,016 images. Both geometry estimators described in Sect.~\ref{sec:deprojection} were applied to identical images. This balanced design provides controlled morphological coverage rather than reproducing the relative frequencies of galaxy types in observational populations.

Inclination and position-angle estimation errors were defined as

\begin{align}
	e_i&=|\hat{i}-i|,
	\label{eq:inclination_error}\\
	e_{\phi}&=\min_{k\in\mathbb{Z}}
	|\hat{\phi}-\phi+180^{\circ}k|,
	\label{eq:position_angle_error}
\end{align}
where $i$ and $\phi$ denote the prescribed inclination and position angles, respectively, and hats denote their estimates. Position-angle errors were evaluated only for $i\geq30^{\circ}$ because the projected major-axis orientation is poorly defined for nearly face-on systems. All finite inclination estimates were retained, including cases in which the geometric correction was disabled.

The applied stretching factor was defined as $s_{\mathrm{app}}=1/q$ when anisotropic correction was performed and $s_{\mathrm{app}}=1$ otherwise. For face-on galaxies, the excess stretching $s_{\mathrm{app}}-1$ quantifies artificial deformation introduced by automatic deprojection.

The residual anisotropy of the combined projection and correction was quantified as
\begin{equation}
	D=\ln\kappa_2(\mathbf{A}\mathbf{P})
	=\ln\frac{\sigma_{\max}(\mathbf{A}\mathbf{P})}
	{\sigma_{\min}(\mathbf{A}\mathbf{P})},
	\label{eq:residual_anisotropy}
\end{equation}
where $\mathbf{P}$ is the imposed linear projection, $\mathbf{A}$ is the applied correction matrix defined by Eq.~\eqref{eq:deprojection_matrix}, and $\kappa_2$ denotes the spectral condition number. When anisotropic correction is omitted, $\mathbf{A}=\mathbf{I}_2$, giving the uncorrected anisotropy
\begin{equation}
	D_0=-\ln(\cos i).
	\label{eq:uncorrected_anisotropy}
\end{equation}

The measure $D$ is non-negative and invariant under isotropic scaling, with $D=0$ corresponding to an isotropic combined transformation. It quantifies residual geometric distortion independently of intrinsic galaxy ellipticity and neural-network prediction error.

\subsubsection{Observational-domain evaluation}

For the Yu and Ho sample, direct synthetic-to-real inference was evaluated on all 79 galaxies, while supervised adaptation was assessed using pooled out-of-fold predictions. For the Hart catalogue, frozen cross-catalogue transfer and catalogue-specific adaptation were evaluated on the same held-out subset of 393 galaxies. The primary evaluation retained all available audited reference angles, including those outside the synthetic training range.

To assess predictive information beyond a constant estimate, the neural-network predictions were compared with training-set median predictors,
\begin{equation}
	\hat{\psi}_{\mathrm{med}}=
	\operatorname{median}\{\psi_k:k\in\mathcal{T}\},
	\label{eq:median_baseline}
\end{equation}
where $\mathcal{T}$ denotes the corresponding training subset. The median minimises the empirical absolute error among constant predictors. It was calculated from the synthetic training set for direct synthetic-to-real inference, separately for each fold and training budget in the Yu and Ho adaptation experiments, and from the Hart training subset for the Hart evaluation. No corresponding test labels were used to construct these reference predictors.

Morphology-resolved evaluation employed Galaxy Zoo 2 classifications \citep{Willett2013,Hart2016}. Reliable bar classifications required vote fractions of at least 0.5 for visible morphological features and a non-edge-on orientation, together with at least ten responses to the bar question. Galaxies with debiased positive or negative bar vote fractions exceeding 0.6 were classified as barred or unbarred, respectively; the remaining objects were assigned to an ambiguous group. All morphology-resolved comparisons employed fixed test predictions without additional training or model selection. These categories were treated as observational morphology indicators rather than definitive physical classifications.

\subsubsection{Performance metrics and statistical analysis}

Regression performance was quantified using the mean absolute error (MAE), root mean square error (RMSE), and, for synthetic images, mean absolute percentage error (MAPE),

\begin{align}
	\mathrm{MAE}
	&=\frac{1}{n}\sum_{k=1}^{n}
	|\hat{\psi}_k-\psi_k|,
	\label{eq:mae}\\
	\mathrm{RMSE}
	&=\sqrt{\frac{1}{n}\sum_{k=1}^{n}
		(\hat{\psi}_k-\psi_k)^2},
	\label{eq:rmse}\\
	\mathrm{MAPE}
	&=\frac{100}{n}\sum_{k=1}^{n}
	\left|\frac{\hat{\psi}_k-\psi_k}{\psi_k}\right|,
	\label{eq:mape}
\end{align}

where $\psi_k$ and $\hat{\psi}_k$ denote the reference and predicted pitch angles, respectively, and $n$ is the number of evaluated galaxies. RMSE assigns greater weight to large prediction errors than MAE \citep{WillmottMatsuura2005}.

Observational performance was additionally characterised by Pearson's correlation coefficient $r$, Spearman's rank correlation coefficient $\rho$, and the coefficient of determination
\begin{equation}
	R^2=1-
	\frac{\sum_{k=1}^{n}(\hat{\psi}_k-\psi_k)^2}
	{\sum_{k=1}^{n}(\psi_k-\bar{\psi})^2},
	\label{eq:r2}
\end{equation}
where $\bar{\psi}$ is the mean reference angle of the evaluated sample. Compression of the predicted angular distribution was assessed by comparing the standard deviations of the reference and predicted angles. Attenuation of their linear relationship was additionally characterised using the ordinary least-squares relationship
\begin{equation}
	\hat{\psi}_k=c_0+c_1\psi_k+\varepsilon_k,
	\label{eq:prediction_slope}
\end{equation}
with slopes $c_1$ substantially below unity indicating attenuation of the linear relationship between predicted and reference angles.

Comparisons between methods $A$ and $B$ were based on paired absolute-error differences,
\begin{equation}
	\Delta_{\mathrm{MAE}}^{A,B}
	=\frac{1}{n}\sum_{k=1}^{n}
	\left(
	|\hat{\psi}_k^A-\psi_k|
	-|\hat{\psi}_k^B-\psi_k|
	\right),
	\label{eq:paired_mae}
\end{equation}
where negative values indicate lower prediction errors for method $A$. Relative MAE reduction with respect to a specified reference predictor was calculated as
\begin{equation}
	\eta_{\mathrm{MAE}}
	=100\left(
	1-\frac{\mathrm{MAE}_{\mathrm{model}}}
	{\mathrm{MAE}_{\mathrm{ref}}}
	\right).
	\label{eq:relative_mae}
\end{equation}

To investigate whether the difference in predictive performance between the Deprojection and Scale configurations varies between barred and unbarred galaxies, the following between-group contrast was evaluated:
\begin{equation}
	\Delta_{\mathrm{bar}}=
	\Delta_{\mathrm{MAE,barred}}^{D,S}
	-
	\Delta_{\mathrm{MAE,unbarred}}^{D,S},
	\label{eq:bar_interaction}
\end{equation}
where $D$ and $S$ in the superscripts denote the Deprojection and Scale configurations, respectively. Positive values indicate a less favourable performance of Deprojection relative to Scale in barred galaxies than in unbarred galaxies.

Percentile-based 95\% confidence intervals were estimated using 10,000 bootstrap replicates. Resampling was performed at the galaxy level for prediction experiments and at the intrinsic-scene level within each inclination for the controlled geometry benchmark. Paired comparisons preserved object-level correspondence, using common valid pairs where required. Morphology-group contrasts were evaluated by resampling within the corresponding groups. The resulting intervals are conditional on the fitted models and available predictions and do not account for variability arising from repeated training or methodological development. Secondary and morphology-resolved comparisons were treated as exploratory, without adjustment for multiple comparisons.

\section{Results}\label{sec:results}

\subsection{Synthetic-domain regression and preprocessing}
\label{sec:synthetic_results}

The synthetic source model trained with full preprocessing and quarter-turn augmentation achieved an MAE of $1.012^{\circ}$, an RMSE of $1.609^{\circ}$, and a MAPE of 7.19\% on the held-out test set of 2,200 galaxies. The effects of preprocessing configurations and rotation augmentation were subsequently assessed through the controlled comparisons summarised in Table~\ref{tab:preprocessing_ablation}.

\begin{table}[htbp]
	\caption{Effects of image preprocessing and rotation augmentation on synthetic-domain pitch-angle prediction. Preprocessing configurations were trained without rotation augmentation, and rotation policies were compared using full preprocessing. Relative MAE reductions are calculated with respect to Raw, whereas paired MAE differences and their 95\% bootstrap confidence intervals are calculated with respect to the no-rotation configuration.}
	\label{tab:preprocessing_ablation}
	\centering
	\small
	\begin{tabular}{lccc}
		\toprule
		Configuration &
		MAE ($^{\circ}$) &
		Reduction (\%) &
		$\Delta$MAE [95\% CI] ($^{\circ}$) \\
		\midrule
		\multicolumn{4}{l}{\textit{Preprocessing ablation}} \\
		Raw & 1.613 & -- & -- \\
		Enhancement & 1.367 & 15.3 & -- \\
		Deprojection & 1.117 & 30.8 & -- \\
		Full & 0.987 & 38.8 & -- \\
		\addlinespace
		\multicolumn{4}{l}{\textit{Rotation ablation}} \\
		No rotation & 0.987 & -- & -- \\
		Arbitrary-angle & 1.082 & -- & 0.095 [0.061, 0.127] \\
		Quarter-turn & 1.012 & -- & 0.025 [$-0.005$, 0.054] \\
		\bottomrule
	\end{tabular}
\end{table}

Relative to Raw, the Deprojection and Enhancement configurations reduced the MAE by 30.8\% and 15.3\%, respectively. Combining both procedures yielded the lowest MAE of $0.987^{\circ}$, a reduction of 38.8\% relative to Raw and 11.6\% relative to Deprojection.

Arbitrary-angle rotation augmentation increased the MAE relative to training without rotation, whereas the confidence interval for the corresponding quarter-turn comparison included zero. The quarter-turn configuration also outperformed arbitrary-angle rotation, with a paired MAE difference of $-0.070^{\circ}$ (95\% CI $[-0.101^{\circ},-0.038^{\circ}]$). This may reflect the absence of interpolation in exact quarter-turn transformations, although interpolation effects were not examined separately. We retained the quarter-turn model for subsequent observational transfer.

\begin{figure}[htbp]
	\centering
	\includegraphics[width=0.75\textwidth]{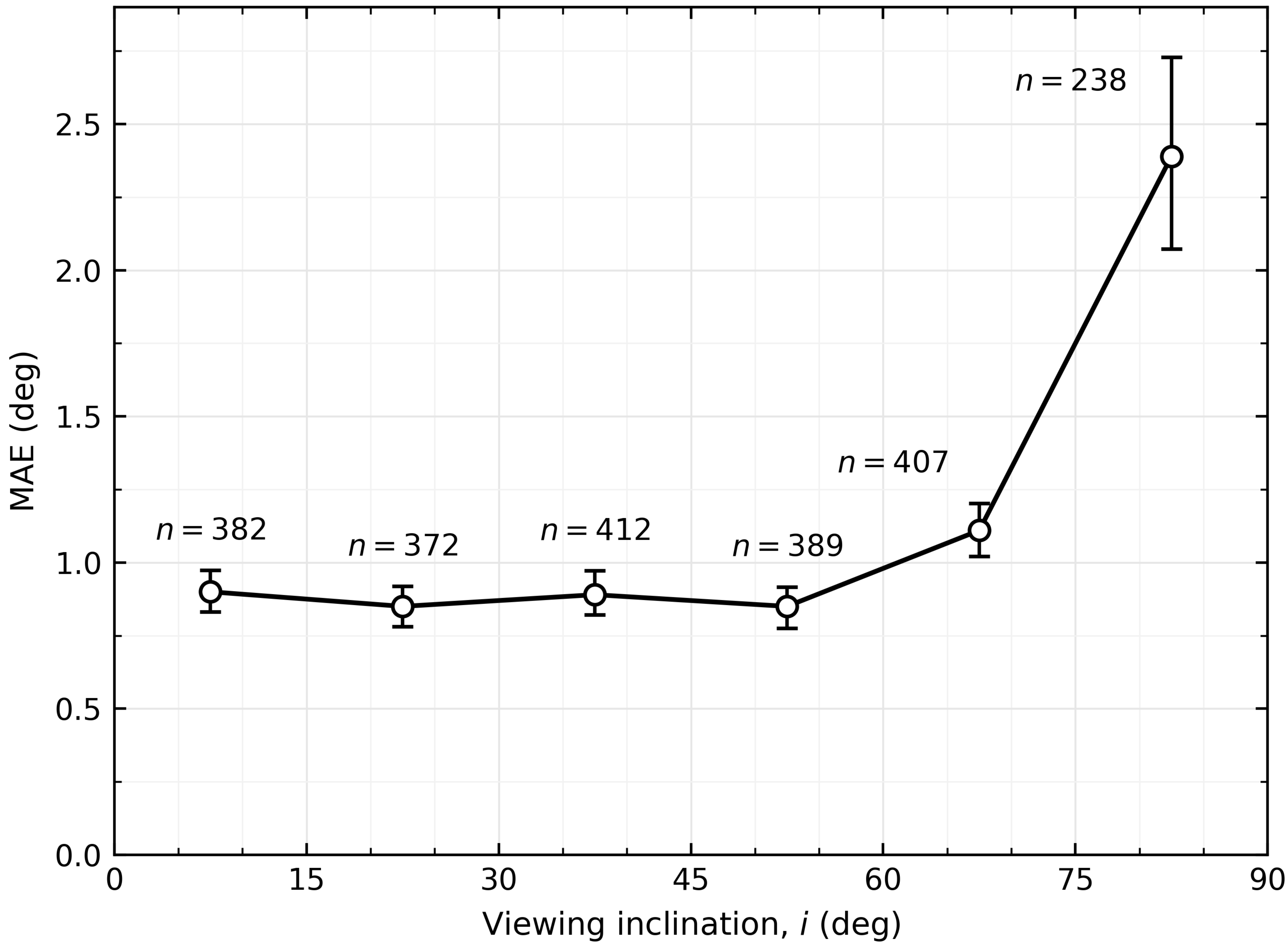}
	\caption{Inclination-dependent MAE on the synthetic test set for the Full configuration with arbitrary-angle rotation augmentation. Points represent successive $15^{\circ}$ inclination intervals, with 95\% bootstrap confidence intervals and sample sizes indicated. The maximum generated inclination is $85^{\circ}$.}
	\label{fig:inclination_mae}
\end{figure}

Figure~\ref{fig:inclination_mae} shows the inclination dependence of the MAE for the Full configuration with arbitrary-angle rotation augmentation (overall MAE of $1.082^{\circ}$). Below $60^{\circ}$, the MAE remained between $0.85^{\circ}$ and $0.90^{\circ}$. It increased to $1.11^{\circ}$ in the $60^{\circ}$--$75^{\circ}$ interval and reached $2.39^{\circ}$ at the highest inclinations.

For the quarter-turn source model, generator-defined flocculence was only weakly correlated with absolute prediction error (Spearman's $\rho=0.054$, nominal $p=0.0118$).

\subsection{Robustness of automatic geometric deprojection}
\label{sec:geometry_robustness}

\begin{figure}[htbp]
	\centering
	\includegraphics[width=\textwidth]{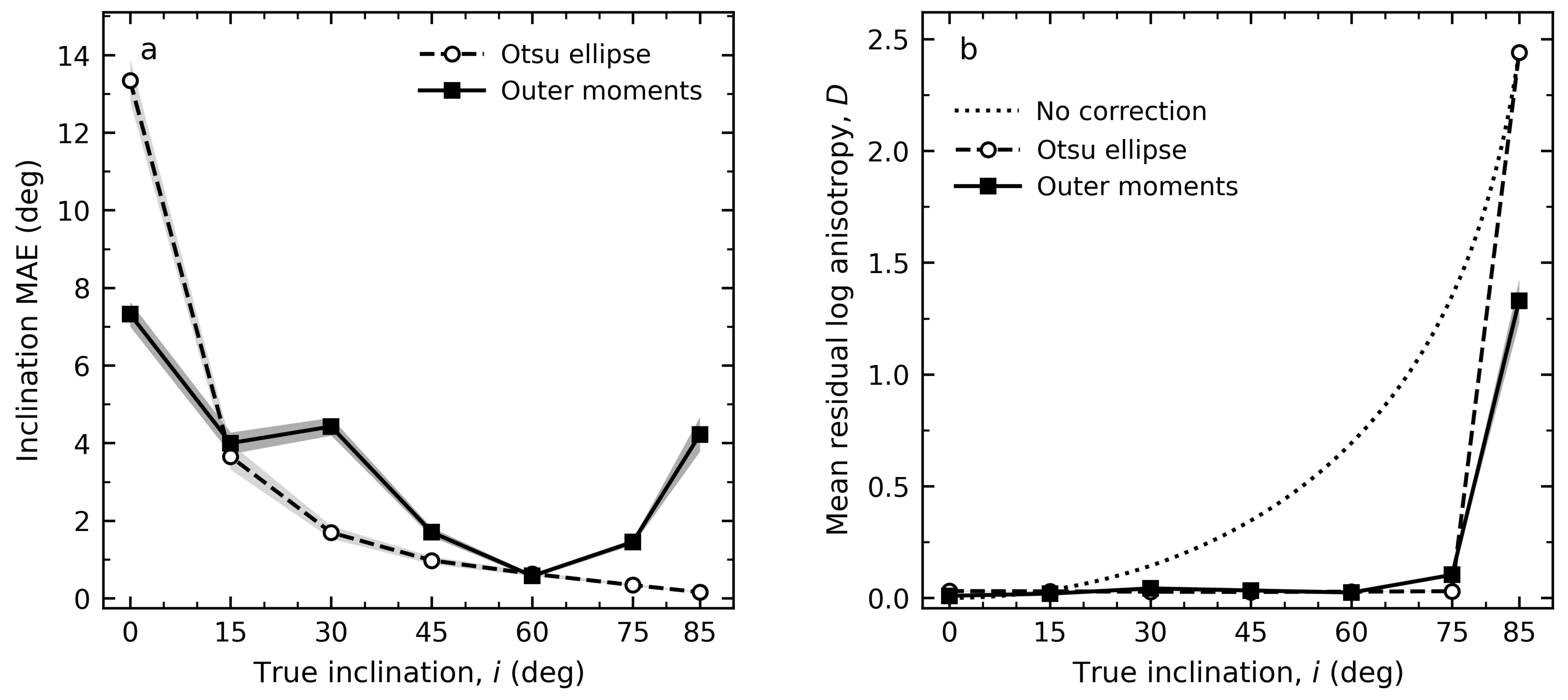}
	\caption{Mean absolute inclination estimation error (left) and mean residual logarithmic anisotropy (right) as functions of true viewing inclination. Shaded regions represent 95\% scene-level bootstrap confidence intervals. The dotted curve indicates the theoretical anisotropy without geometric correction.}
	\label{fig:geometry_inclination}
\end{figure}

Accurate estimation of disc orientation does not necessarily ensure accurate geometric correction. To examine this distinction, we compare inclination errors and residual anisotropy for Otsu-based ellipse fitting and outer-region moment estimation using the geometry benchmark described in Sect.~\ref{sec:geometry_design}. The results are shown in Fig.~\ref{fig:geometry_inclination}.

The relative performance of the two estimators depends strongly on viewing inclination. For face-on galaxies, outer-region moment estimation reduced the inclination MAE from $13.341^{\circ}$ to $7.320^{\circ}$, corresponding to a relative reduction of 45.1\%. The paired difference was $-6.021^{\circ}$ (95\% CI $[-6.551^{\circ},-5.537^{\circ}]$). At intermediate and high inclinations, however, ellipse fitting frequently provided more accurate inclination estimates. Conversely, outer-region moment estimation yielded lower position-angle errors at inclinations of $30^{\circ}$, $45^{\circ}$, and $60^{\circ}$.

Both procedures reduced residual anisotropy relative to the uncorrected projection between $15^{\circ}$ and $75^{\circ}$, although neither consistently outperformed the other. The distinction between geometry estimation and geometric correction is particularly evident at $85^{\circ}$. Despite an inclination MAE of only $0.157^{\circ}$, ellipse fitting yielded axis ratios below the prescribed threshold for all 288 images, so no correction was applied and the residual anisotropy remained at $D=2.440$. Outer-region moment estimation yielded a larger inclination MAE of $4.221^{\circ}$ but permitted correction of 188 images (65.3\%), reducing the mean residual anisotropy to 1.330.

\begin{figure}[htbp]
	\centering
	\includegraphics[width=\textwidth]{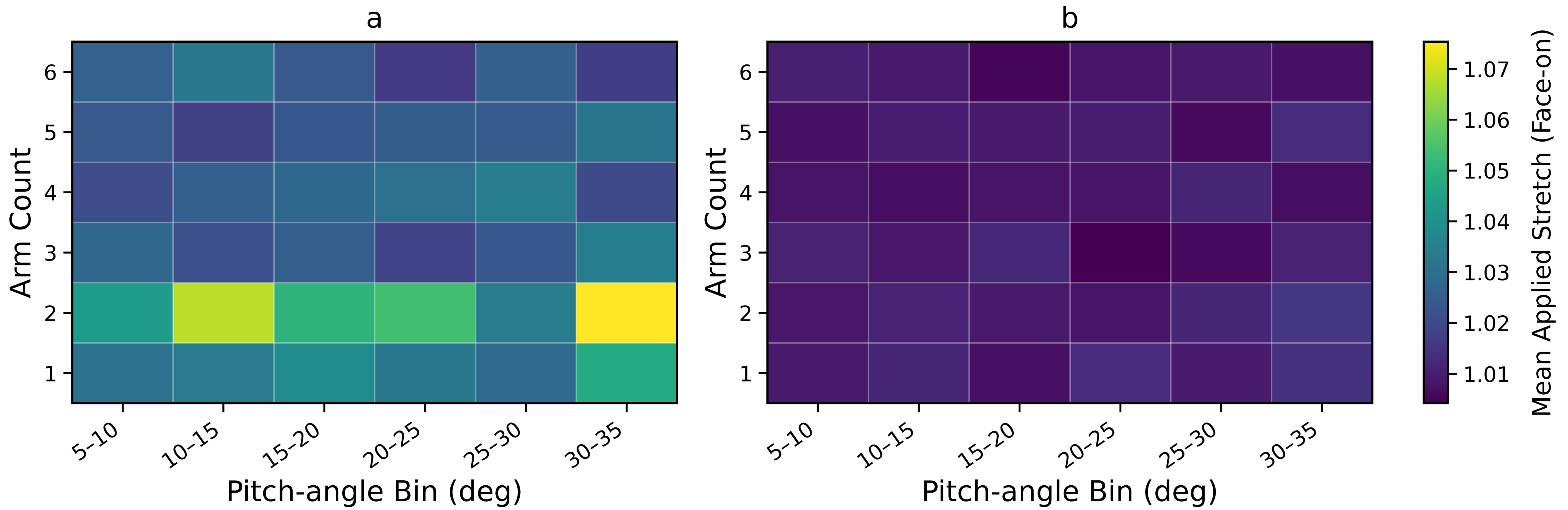}
	\caption{Mean applied anisotropic stretching factor for face-on synthetic galaxies obtained using Otsu-based ellipse fitting (left) and outer-region moment estimation (right). Each cell represents eight galaxy models, including barred and unbarred configurations. Both panels share a common colour scale; unity corresponds to the absence of anisotropic stretching.}
	\label{fig:geometry_faceon}
\end{figure}

Face-on galaxies require no anisotropic correction under our projection model. However, intrinsic disc ellipticity, spiral arms, central bars, foreground sources, and noise can introduce departures from axial symmetry, leading to spurious inclination estimates and artificial deformation. Figure~\ref{fig:geometry_faceon} shows the magnitude of this deformation as a function of arm multiplicity and pitch angle.

Across the 288 face-on galaxies, outer-region moment estimation reduced the mean applied stretching factor from 1.03165 to 1.00943. Relative to unity, this corresponds to a reduction in mean excess stretching of 70.2\%. The paired difference was $-0.02222$ (95\% CI $[-0.02483,-0.01980]$). The mean residual logarithmic anisotropy likewise decreased from 0.03091 to 0.00936, with a paired difference of $-0.02155$ (95\% CI $[-0.02402,-0.01922]$). Stretching exceeding 10\% occurred in five galaxies with ellipse fitting and in none with outer-region moment estimation.

The reduction in mean stretching was observed in all 36 combinations of arm multiplicity and pitch-angle interval. Two-armed galaxies were particularly susceptible to artificial deformation: outer-region moment estimation reduced their mean stretching factor from 1.05418 to 1.01083. Nevertheless, both estimators introduced non-zero distortions even in the absence of projection-induced foreshortening.

The benchmark does not isolate the individual contributions of intrinsic morphology, foreground sources, and noise to the observed distortions. Nor does it establish whether more accurate geometric correction necessarily improves pitch-angle regression.

\subsection{Synthetic-to-real transfer and limited-label adaptation}
\label{sec:real_results}

The accuracy achieved on synthetic images did not carry over to the Yu and Ho sample. Direct inference using the frozen synthetic model yielded an MAE of $8.279^{\circ}$, compared with $6.394^{\circ}$ for the synthetic training-set median. The paired MAE difference was $1.885^{\circ}$ (95\% CI $[0.762^{\circ},3.003^{\circ}]$), and the coefficient of determination was negative ($R^2=-0.780$).

Table~\ref{tab:learning_budget} compares the four combinations of model initialisation and learning objective across different training budgets. With only ten labelled galaxies, the prediction errors were close to those of the corresponding median predictors. The largest reduction in MAE with increasing training budget was observed for the synthetic-pretrained multitask model, from $6.648^{\circ}$ to $5.549^{\circ}$.

\begin{table}[htbp]
	\caption{Pitch-angle prediction MAE ($^{\circ}$) for different observational training budgets, initialisation strategies, and learning objectives. All values are calculated from pooled out-of-fold predictions for the same 79 galaxies. Maximum denotes the full available training subset, comprising 50--52 galaxies depending on the outer fold.}
	\label{tab:learning_budget}
	\centering
	\small
	\begin{tabular}{lcccc}
		\toprule
		Configuration & 10 & 20 & 40 & Maximum \\
		\midrule
		ImageNet + regression
		& 6.319 & 6.062 & 6.229 & 5.928 \\
		Synthetic + regression
		& 6.318 & 5.993 & 6.010 & 5.958 \\
		ImageNet + multitask
		& 6.258 & 6.251 & 5.986 & 5.737 \\
		Synthetic + multitask
		& 6.648 & 5.881 & 5.924
		& 5.549 \\
		\midrule
		Training median
		& 6.382 & 6.362 & 6.361 & 6.350 \\
		\bottomrule
	\end{tabular}
\end{table}

At the maximum training budget, the synthetic-pretrained multitask model achieved the lowest MAE. However, the confidence interval for its difference from the corresponding ImageNet-initialised model included zero ($\Delta\mathrm{MAE}=-0.187^{\circ}$, 95\% CI $[-0.833^{\circ},0.488^{\circ}]$). The same was true of all paired comparisons between initialisation strategies.

The contribution of auxiliary ordinal supervision also varied with training budget. For synthetic-pretrained models, multitask learning increased the MAE by $0.330^{\circ}$ (95\% CI $[0.008^{\circ},0.641^{\circ}]$) at the smallest budget, whereas at the maximum budget it reduced the MAE by $0.408^{\circ}$ (95\% CI for the signed difference $[-0.889^{\circ},0.047^{\circ}]$). The latter difference was statistically inconclusive.

We used the synthetic-pretrained multitask model at the maximum training budget as the reference for ensemble-based adaptation. Validation-based selection favoured unweighted ensembles in two outer folds and balanced-sampling ensembles in the remaining three. Affine calibration was not selected in any fold. Table~\ref{tab:real_baseline} compares the resulting predictions with those of the reference model and direct synthetic-to-real inference.

\begin{table}[htbp]
	\caption{Predictive performance on the Yu and Ho sample of 79 galaxies. Adapted and Ensemble denote pooled out-of-fold predictions at the maximum training budget. Angular errors and paired MAE differences are expressed in degrees.}
	\label{tab:real_baseline}
	\centering
	\small
	\begin{tabular}{@{}lccc@{}}
		\toprule
		Metric & Synthetic-only & Adapted & Ensemble \\
		\midrule
		MAE
		& 8.279 & 5.549 & 5.364 \\
		95\% CI for MAE
		& $[7.103,9.487]$
		& $[4.642,6.491]$
		& $[4.445,6.309]$ \\
		RMSE
		& 9.912 & 6.931 & 6.801 \\
		$R^2$
		& $-0.780$ & 0.130 & 0.162 \\
		Pearson's $r$
		& 0.183 & 0.387 & 0.407 \\
		95\% CI for $r$
		& $[-0.034,0.396]$
		& $[0.206,0.550]$
		& $[0.213,0.573]$ \\
		Spearman's $\rho$
		& 0.244 & 0.412 & 0.417 \\
		Regression slope
		& 0.118 & 0.202 & 0.188 \\
		95\% CI for slope
		& $[-0.022,0.259]$
		& $[0.105,0.301]$
		& $[0.098,0.283]$ \\
		\midrule
		Median baseline MAE
		& 6.394 & 6.350 & 6.350 \\
		Median baseline RMSE
		& 7.595 & 7.480 & 7.480 \\
		$\Delta$MAE
		& $+1.885$ & $-0.801$ & $-0.986$ \\
		95\% CI for $\Delta$MAE
		& $[0.762,3.003]$
		& $[-1.547,-0.037]$
		& $[-1.674,-0.269]$ \\
		\bottomrule
	\end{tabular}
\end{table}

Both adapted models achieved lower MAEs than their fold-specific median predictors, with paired confidence intervals excluding zero. The selected ensemble achieved an MAE of $5.364^{\circ}$, 15.5\% below that of the median predictor. The confidence interval for its difference from the reference adapted model, however, included zero ($\Delta\mathrm{MAE}=-0.185^{\circ}$, 95\% CI $[-0.562^{\circ},0.182^{\circ}]$).

\begin{figure}[htbp]
	\centering
	\includegraphics[width=\textwidth]{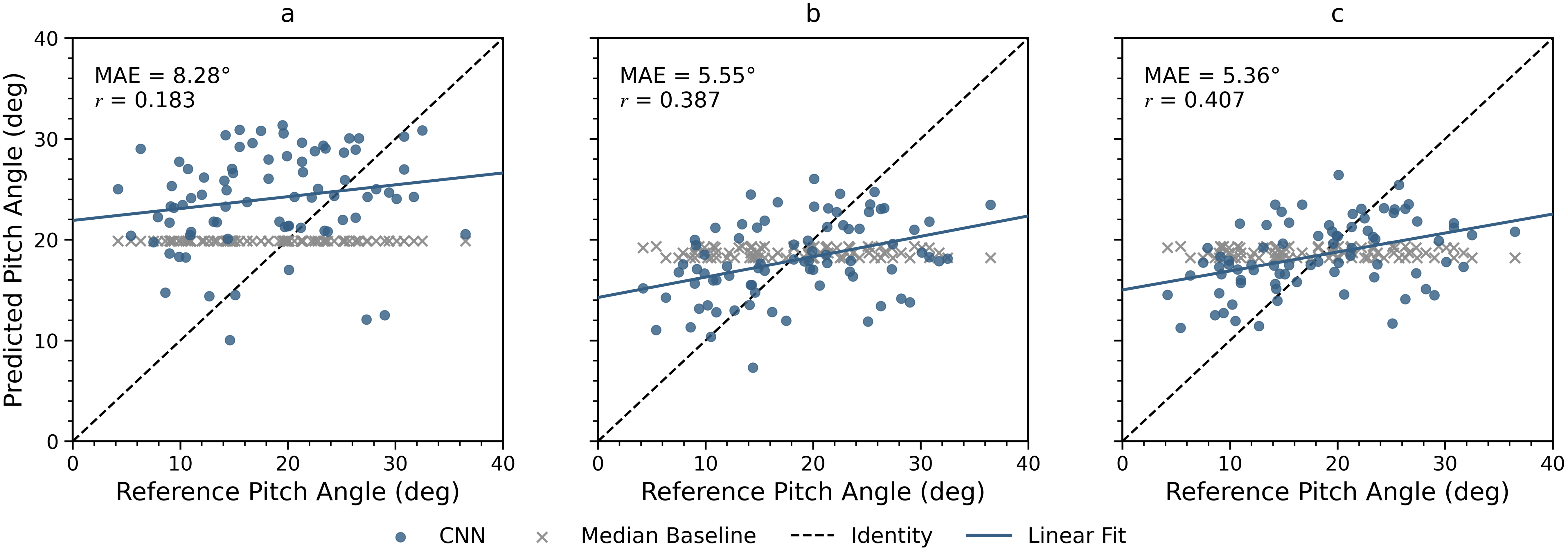}
	\caption{Predicted versus reference pitch angles for the 79 galaxies in the Yu and Ho sample: (a) direct synthetic-to-real inference, (b) supervised adaptation, and (c) ensemble-based adaptation. Filled circles denote neural-network predictions, crosses indicate median-based predictions, dashed lines represent perfect agreement, and solid lines show ordinary least-squares fits. All panels share identical axis limits.}
	\label{fig:real_scatter}
\end{figure}

Supervised adaptation improved the correlation between predicted and reference pitch angles (Fig.~\ref{fig:real_scatter}). Pearson's $r$ increased from 0.183 for direct transfer to 0.407 for the selected ensemble, while $R^2$ increased from $-0.780$ to 0.162. Nevertheless, the distribution of predicted angles remained substantially narrower than that of the reference measurements, with standard deviations of $3.456^{\circ}$ and $7.477^{\circ}$, respectively. The regression slopes also remained well below unity.

\subsection{Cross-catalogue transfer and large-sample adaptation}\label{sec:hart_validation}

The gains obtained through adaptation to the Yu and Ho sample did not carry over to the Hart catalogue. The frozen reference and selected ensembles achieved MAE values of $6.209^{\circ}$ and $6.183^{\circ}$, respectively, both exceeding that of the Hart training-set median predictor ($5.644^{\circ}$). The corresponding paired MAE differences were $0.565^{\circ}$ (95\% CI $[0.304^{\circ},0.820^{\circ}]$) and $0.538^{\circ}$ (95\% CI $[0.278^{\circ},0.793^{\circ}]$). Both transferred ensembles exhibited negligible correlations with the reference measurements.

Table~\ref{tab:hart_initialisation} compares model initialisation, learning objectives, and preprocessing configurations after adaptation to the Hart catalogue. Among the four configurations using full preprocessing, the synthetic-pretrained regression model achieved the lowest test MAE of $5.563^{\circ}$. The confidence interval for its difference from the corresponding ImageNet-initialised model included zero ($\Delta\mathrm{MAE}=-0.074^{\circ}$, 95\% CI $[-0.207^{\circ},0.059^{\circ}]$), as did those for the remaining paired comparisons of initialisation strategies and learning objectives.

\begin{table}[htbp]
	\caption{Effects of model initialisation, learning objectives, and image preprocessing on predictive performance for the Hart catalogue. All initialisation and learning-objective comparisons employ full preprocessing, whereas the additional preprocessing configurations employ synthetic initialisation and multitask learning. All configurations were trained independently using identical data partitions and the same initial random seed.}
	\label{tab:hart_initialisation}
	\centering
	\small
	\begin{tabular}{lccccc}
		\toprule
		Configuration & Val. MAE & Test MAE & Test RMSE & $R^2$ & $r$ \\
		& ($^{\circ}$) & ($^{\circ}$) & ($^{\circ}$) & & \\
		\midrule
		\multicolumn{6}{l}{\textit{Initialisation and learning objectives}} \\
		ImageNet + regression & 5.488 & 5.637 & 7.151 & 0.008 & 0.129 \\
		Synthetic + regression & 5.444 & 5.563 & 7.116 & 0.018 & 0.162 \\
		ImageNet + multitask & 5.463 & 5.632 & 7.135 & 0.012 & 0.172 \\
		Synthetic + multitask (Full) & 5.423 & 5.639 & 7.143 & 0.010 & 0.168 \\
		\addlinespace
		\multicolumn{6}{l}{\textit{Additional preprocessing configurations}} \\
		Raw & 5.309 & 5.473 & 7.052 & 0.035 & 0.220 \\
		Scale & 5.384 & 5.466 & 7.062 & 0.032 & 0.225 \\
		Deprojection & 5.440 & 5.537 & 7.091 & 0.025 & 0.225 \\
		\bottomrule
	\end{tabular}
\end{table}

In contrast to the synthetic experiments, full preprocessing did not yield the lowest MAE on the Hart sample. Isotropic scale normalisation and direct resizing achieved test MAEs of $5.466^{\circ}$ and $5.473^{\circ}$, respectively, compared with $5.639^{\circ}$ for full preprocessing. The paired differences relative to Full were $-0.166^{\circ}$ for Raw, $-0.174^{\circ}$ for Scale, and $-0.102^{\circ}$ for Deprojection, with corresponding 95\% confidence intervals of $[-0.379^{\circ},0.044^{\circ}]$, $[-0.383^{\circ},0.042^{\circ}]$, and $[-0.287^{\circ},0.073^{\circ}]$. None of these intervals excluded zero.

Following the selection procedure described in Sect.~\ref{sec:model}, we retained Raw for the final two-model ensemble because it yielded the lowest validation MAE of $5.309^{\circ}$. Table~\ref{tab:hart_validation} compares this ensemble with the frozen ensembles and the training-set median predictor.

\begin{table}[htbp]
	\caption{Predictive performance on the common held-out Hart test subset of 393 galaxies. The frozen ensembles were previously adapted to the Yu and Ho sample and evaluated without further weight optimisation, whereas the Hart-adapted ensemble was trained using the Hart training subset.}
	\label{tab:hart_validation}
	\centering
	\small
	\begin{tabular}{lccccc}
		\toprule
		Method & MAE ($^{\circ}$) & RMSE ($^{\circ}$) & $R^2$ & $r$ & $\rho$ \\
		\midrule
		Training median & 5.644 & 7.227 & $-0.013$ & -- & -- \\
		Frozen reference ensemble & 6.209 & 8.002 & $-0.242$ & $-0.037$ & $-0.049$ \\
		Frozen selected ensemble & 6.183 & 7.905 & $-0.212$ & $-0.013$ & $-0.025$ \\
		Hart-adapted ensemble & 5.462 & 7.011 & 0.046 & 0.232 & 0.222 \\
		\bottomrule
	\end{tabular}
\end{table}

The Hart-adapted ensemble achieved an MAE of $5.462^{\circ}$ (95\% CI $[5.035^{\circ},5.909^{\circ}]$), 11.6\% below that of the frozen selected ensemble. The paired MAE difference was $-0.720^{\circ}$ (95\% CI $[-1.026^{\circ},-0.406^{\circ}]$). However, the confidence interval for the difference from the training-set median predictor included zero ($\Delta\mathrm{MAE}=-0.182^{\circ}$, 95\% CI $[-0.390^{\circ},0.030^{\circ}]$).

\begin{figure}[htbp]
	\centering
	\includegraphics[width=\textwidth]{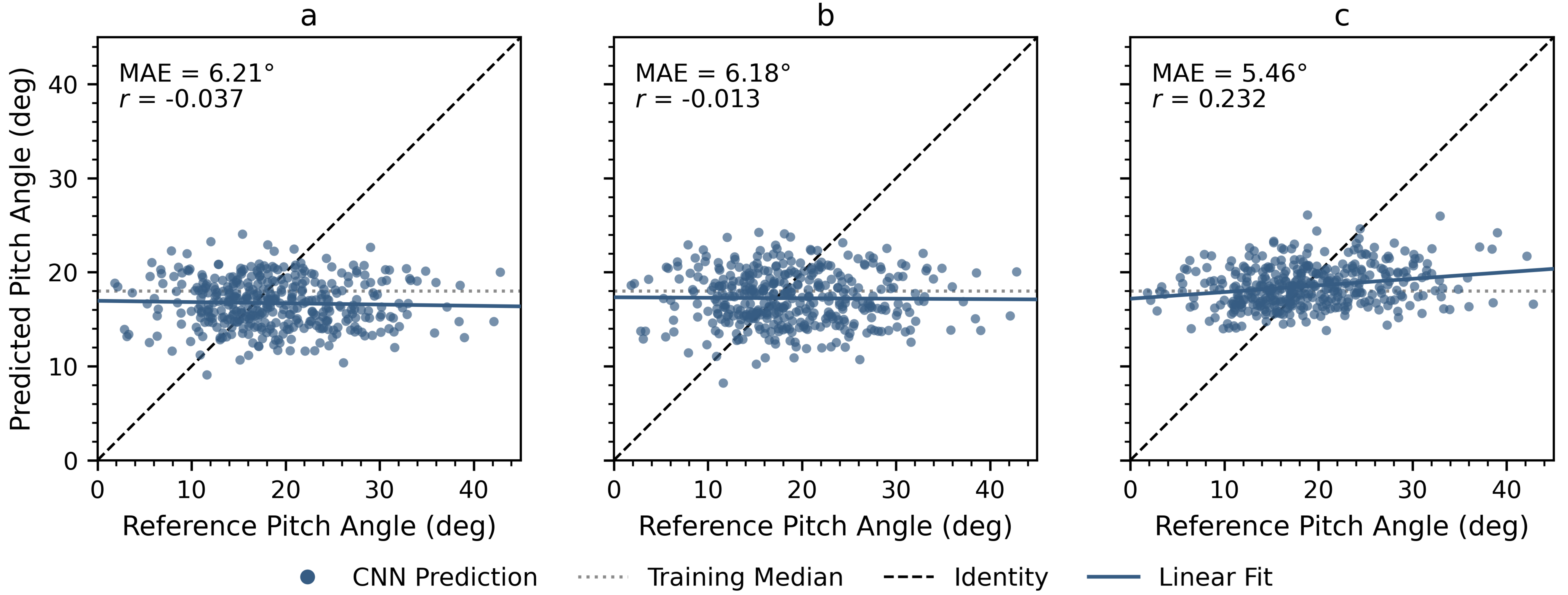}
	\caption{Predicted versus reference pitch angles on the held-out Hart test subset: (a) frozen reference ensemble, (b) frozen selected ensemble, and (c) Hart-adapted ensemble. Dashed lines indicate perfect agreement, dotted lines represent the training-set median predictor, and solid lines show ordinary least-squares regression fits.}
	\label{fig:hart_scatter}
\end{figure}

As shown in Fig.~\ref{fig:hart_scatter}, supervised adaptation recovered a positive association with the reference measurements ($r=0.232$, 95\% CI $[0.131,0.331]$), although the coefficient of determination remained low ($R^2=0.046$).

The predicted pitch-angle distribution remained substantially compressed after adaptation. Reference angles ranged from $1.829^{\circ}$ to $42.819^{\circ}$, whereas the ensemble predictions ranged from $13.812^{\circ}$ to $26.113^{\circ}$. The standard deviations of the reference and predicted angles were $7.189^{\circ}$ and $2.190^{\circ}$, respectively, and the regression slope was 0.071.

Table~\ref{tab:hart_pitch_bins} quantifies the dependence of prediction error on the reference pitch angle. The ensemble systematically overestimated small pitch angles and underestimated large ones. Although its MAE was numerically lower than that of the median predictor in the two upper angular intervals, substantial systematic errors persisted.

\begin{table}[htbp]
	\caption{Prediction errors of the Hart-adapted ensemble and the training-set median predictor stratified by reference pitch angle. Bias is defined as the mean predicted minus reference pitch angle.}
	\label{tab:hart_pitch_bins}
	\centering
	\small
	\begin{tabular}{lcccc}
		\toprule
		Reference angle & $n$ & Median MAE & Ensemble MAE & Ensemble bias \\
		& & ($^{\circ}$) & ($^{\circ}$) & ($^{\circ}$) \\
		\midrule
		$[0^{\circ},10^{\circ})$ & 33 & 11.115 & 11.172 & $+11.172$ \\
		$[10^{\circ},20^{\circ})$ & 206 & 2.985 & 3.317 & $+2.873$ \\
		$[20^{\circ},30^{\circ})$ & 123 & 6.140 & 5.385 & $-5.356$ \\
		$\geq30^{\circ}$ & 31 & 15.525 & 13.944 & $-13.944$ \\
		\bottomrule
	\end{tabular}
\end{table}

\subsection{Morphology-dependent predictive performance}\label{sec:bar_analysis}

Following the Galaxy Zoo 2 classification criteria defined in Sect.~\ref{sec:metrics}, the Hart test subset comprised 112 barred, 217 unbarred, and 64 ambiguously classified galaxies. Table~\ref{tab:bar_analysis} presents the prediction errors of the individual preprocessing configurations, the selected ensemble, and the training-set median predictor across these morphological groups.

\begin{table}[htbp]
	\caption{Mean absolute errors (MAE) of spiral-arm pitch-angle predictions for barred, unbarred, and ambiguously classified galaxies in the Hart test subset. All errors are expressed in degrees.} \label{tab:bar_analysis}
	\centering
	\small
	\begin{tabular}{lccc}
		\toprule
		Method & Barred & Unbarred & Ambiguous \\
		& ($n=112$) & ($n=217$) & ($n=64$) \\
		\midrule
		Training median & 6.366 & 5.503 & 4.861 \\
		Raw & 6.258 & 5.441 & 4.209 \\
		Scale & 5.991 & 5.589 & 4.126 \\
		Deprojection & 6.069 & 5.510 & 4.700 \\
		Full & 6.328 & 5.633 & 4.454 \\
		Selected ensemble & 6.184 & 5.468 & 4.181 \\
		\bottomrule
	\end{tabular}
\end{table}

Prediction errors were numerically higher for barred than for unbarred galaxies across all configurations. For the selected ensemble, the between-group difference was $0.716^{\circ}$ (95\% CI $[-0.263^{\circ},1.710^{\circ}]$), compared with $0.864^{\circ}$ (95\% CI $[-0.221^{\circ},1.963^{\circ}]$) for the median predictor. Neither difference was statistically conclusive. The median predictor exhibits a similar difference without using any image information, suggesting that the larger errors for barred galaxies cannot be attributed solely to the presence of bars in the input images.

The reference pitch-angle distributions also differed between the morphological groups. Barred galaxies exhibited a mean reference angle of $19.796^{\circ}$ and a standard deviation of $7.903^{\circ}$, compared with $18.183^{\circ}$ and $7.082^{\circ}$ for unbarred galaxies, and $19.444^{\circ}$ and $6.005^{\circ}$ for ambiguously classified galaxies. Given the compression of the predicted angular distribution discussed in Sect.~\ref{sec:hart_validation}, the broader reference distribution of barred galaxies may partly account for their larger prediction errors.

\begin{figure}[htbp]
	\centering
	\includegraphics[width=\textwidth]{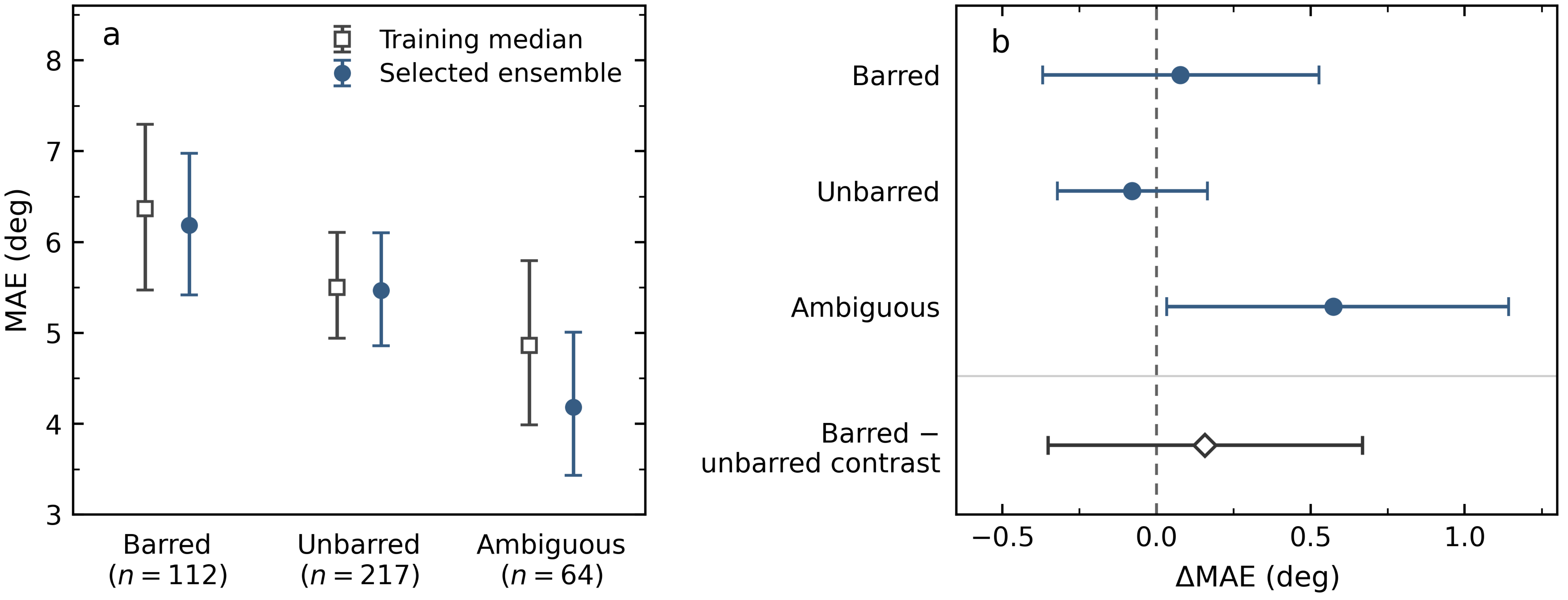}
	\caption{Morphology-resolved predictive performance on the Hart test subset: (a) MAE of the training-set median predictor and the selected ensemble; (b) paired MAE differences between the Deprojection and Scale configurations. The open diamond denotes the between-group contrast for barred and unbarred galaxies. Error bars represent percentile-based 95\% bootstrap confidence intervals. The vertical dashed line indicates zero difference; negative values correspond to lower errors for Deprojection.}
	\label{fig:bar_morphology}
\end{figure}

Figure~\ref{fig:bar_morphology}(b) compares the predictive performance of the Deprojection and Scale configurations. Deprojection increased the MAE by $0.077^{\circ}$ for barred galaxies (95\% CI $[-0.369^{\circ},0.528^{\circ}]$) and reduced it by $0.080^{\circ}$ for unbarred galaxies (95\% CI $[-0.321^{\circ},0.165^{\circ}]$). The between-group contrast defined by Eq.~\eqref{eq:bar_interaction} was $0.157^{\circ}$ (95\% CI $[-0.353^{\circ},0.668^{\circ}]$). Similarly, the between-group contrast for Full relative to Raw was $-0.123^{\circ}$ (95\% CI $[-0.633^{\circ},0.377^{\circ}]$). Neither comparison established a differential effect of preprocessing between barred and unbarred galaxies.

For ambiguously classified galaxies, Deprojection increased the MAE relative to Scale by $0.574^{\circ}$ (95\% CI $[0.033^{\circ},1.143^{\circ}]$). Although the confidence interval excluded zero, this exploratory comparison does not establish a relationship between bar presence and the relative performance of the two configurations.

Our results therefore provide no conclusive evidence that the relative performance of Deprojection and Scale depends on bar morphology.

\section{Discussion}\label{sec:discussion}

\subsection{Synthetic modelling and observational-domain adaptation}
The discrepancy between synthetic and observational prediction accuracy can arise from differences in both galaxy morphology and the definition of the regression target. Although our generator incorporates substantial photometric and morphological variability, the geometry of its spiral arms remains more constrained than that of real galaxies. In particular, the local width perpendicular to a spiral arm scales approximately as $w\sin\psi$, where $w$ is the azimuthal width parameter. The network may therefore exploit a relationship between arm width and pitch angle that is not necessarily present in real galaxies. Observational reference angles also depend on the measurement technique and the portions of the spiral structure selected for analysis.

Supervised adaptation partially compensates for these differences. On the Yu and Ho sample, it reduced the MAE below that of the fold-specific median predictor. Neither synthetic pretraining nor auxiliary ordinal supervision, however, consistently improved prediction accuracy. Adaptation to the Hart catalogue improved performance relative to frozen cross-catalogue inference, but did not establish an advantage over the training-set median in terms of MAE. Differences in sample composition, imaging characteristics, reference measurements, and training protocols prevent us from attributing the observed behaviour to sample size alone.

\subsection{Geometry-aware preprocessing and morphological variability}

Geometric preprocessing and spatial--frequency enhancement improved regression accuracy on synthetic images, but their benefits were not reproduced after adaptation to the Hart catalogue. Geometric correction compensates for projection-induced foreshortening, yet it can distort spiral structure when disc orientation is estimated incorrectly. Similarly, contrast enhancement can emphasise features unrelated to the spiral arms. Since the Deprojection configuration also involves centring, resizing, and interpolation, our comparisons do not isolate the effect of anisotropic stretching alone. Differences between the synthetic and observational training protocols further complicate a direct comparison.

The geometry benchmark illustrates a distinction between estimating disc orientation and correcting projection-induced distortion. At high inclinations, an accurate axis-ratio estimate may prevent deprojection altogether if the estimated ratio falls below the prescribed threshold. Conversely, an inaccurate estimate may still permit partial correction. In face-on galaxies, where no correction is required under the adopted projection model, outer-region moment estimation substantially reduces artificial stretching. These results argue against applying automatic deprojection indiscriminately.

Although central bars can interfere with disc geometry estimation, our observational experiments provide no conclusive evidence that the relative performance of Deprojection and Scale depends on bar classification. The larger errors for barred galaxies are also observed for the median predictor, suggesting that differences in the reference pitch-angle distributions may contribute to this behaviour.

\subsection{Astrophysical implications and limitations}

Established pitch-angle measurement techniques rely on Fourier decomposition, spiral-arm segmentation, template matching, or probabilistic morphological reconstruction \citep{Davis2012,SavchenkoReshetnikov2013,DavisHayes2014,Shields2022,Lingard2021}. Our approach instead estimates a global pitch angle directly from image pixels. This offers the potential for rapid inference after training, although we have not benchmarked either computational efficiency or measurement accuracy against these techniques. Furthermore, a single angle cannot describe radial and arm-to-arm variations in spiral structure, particularly in galaxies with fragmented arms.

The principal obstacle to astrophysical applications is the compression of the predicted pitch-angle distribution. Pitch angle has been linked to stellar mass, central velocity dispersion, rotation-curve shape, and supermassive black-hole mass \citep{YuHo2019,DavisGrahamSeigar2017}, and its distribution provides information about spiral structure \citep{Hart2017,Lingard2021}. Systematic overestimation of small angles and underestimation of large angles may distort the inferred distributions and their correlations with other galactic properties. A low MAE alone is therefore insufficient to establish the astrophysical utility of a regression model.

Two further limitations concern the evaluation protocol and predictive uncertainty. Both observational catalogues were examined during methodological development, so neither constitutes a fully blind external validation. The confidence intervals quantify uncertainty conditional on the fitted models, and the predictions lack calibrated uncertainties for individual galaxies.

Before neural-network estimates can be used in quantitative studies of galaxy populations, it is necessary to establish that they adequately recover the distribution of observed pitch angles and preserve the correlations of pitch angle with other galactic properties.

\section{Conclusions}\label{sec:conclusions}

Our experiments reveal a substantial difference between the accuracy of spiral-arm pitch-angle regression in synthetic and observational galaxies. On 2,200 synthetic test images, geometric preprocessing and spatial--frequency enhancement reduced the MAE from $1.613^{\circ}$ to $0.987^{\circ}$ without rotation augmentation. The quarter-turn model retained for observational transfer achieved an MAE of $1.012^{\circ}$. These gains from preprocessing were not reproduced in the Hart experiments.

The geometry benchmark reveals a limitation of automatic deprojection. Automatic deprojection can distort even face-on galaxies, for which no anisotropic correction is required under the adopted projection model. Estimating disc geometry from the outer galactic regions reduced the mean excess stretching by 70.2\% relative to Otsu-based ellipse fitting. Neither estimator, however, was uniformly superior across viewing inclinations, and the observational experiments did not establish a differential effect of the Deprojection configuration relative to Scale between barred and unbarred galaxies.

Direct synthetic-to-real inference performed worse than median-based prediction. Supervised adaptation to the Yu and Ho sample reduced the cross-validated ensemble MAE to $5.364^{\circ}$, 15.5\% below that of the fold-specific median predictor under the adopted evaluation protocol. Adaptation to the Hart catalogue yielded an MAE of $5.462^{\circ}$ on 393 held-out galaxies, an improvement of 11.6\% relative to the frozen selected ensemble. Its advantage over the training-set median, however, was not established. Nor did we find consistent independent benefits from synthetic pretraining or auxiliary ordinal supervision.

The compression of the predicted pitch-angle distribution is particularly problematic for astrophysical applications. A model that systematically overestimates tightly wound spirals and underestimates loosely wound spirals may distort the astrophysical relationships that pitch-angle measurements are intended to reveal. Future developments should therefore address not only prediction accuracy but also the recovery of the observed pitch-angle distribution and the quantification of uncertainty in individual estimates.

\bmhead{Acknowledgements} We thank the anonymous reviewer for constructive comments and suggestions that substantially improved the manuscript. We acknowledge the Sloan Digital Sky Survey and the Galaxy Zoo project for providing astronomical imaging data and morphological classifications. We also thank the researchers who made their pitch-angle measurements publicly available.

\textbf{Funding.} This work was supported by the Russian Science Foundation (grant no. 23-71-00016, https://rscf.ru/project/23-71-00016/). The research is carried out using the equipment of the shared research facilities of HPC computing resources at Lomonosov Moscow State University.

\textbf{Data availability.} The observational images used in this study were obtained from publicly available Sloan Digital Sky Survey (SDSS) data and the Galaxy Zoo 2 image archive \citep{Willett2013Dataset}. Reference pitch-angle measurements were obtained from the catalogue of \citet{YuHo2019} and the Galaxy PAnDa compilation \citep{WadsackStewart2026} of the measurements reported by \citet{Hart2017}. The synthetic galaxy images were generated using the software developed for this study, which is available in the GitHub repository specified in the Code availability statement.

\textbf{Code availability.} The source code for synthetic galaxy generation, image preprocessing, neural network training, inference, and statistical analysis is publicly available at \url{https://github.com/maximvpolyakov/galaxy-pitch-angle}.

\textbf{Author contributions.} R.R.Y. contributed to software development, synthetic galaxy modelling, implementation of the image preprocessing and deep-learning algorithms, and computational experiments. M.V.P. contributed to the conceptualisation of the study, methodological design, algorithm and software development, computational experiments, interpretation of the results, and manuscript preparation and revision.





\end{document}